\documentclass[aps,prb,twocolumn,superscriptaddress]{revtex4-2}
\usepackage[english]{babel}
\usepackage{amsmath,amssymb,braket,pifont,amsthm,lipsum}
\usepackage{amsfonts}
\usepackage[pdfborder={0 0 0}, colorlinks=true, urlcolor=blue,linkcolor=blue, citecolor=blue]{hyperref}
\usepackage{color}
\usepackage{graphicx}
\usepackage{epstopdf}
\usepackage{float}
\usepackage{subfigure}
\usepackage{ulem}
\usepackage{url}
\usepackage{lineno}

\definecolor{newtxtcolor1}{rgb}{0.8, 0, 0.2}

\begin{document}

 \title{Real-Space Fragmentation and Entanglement Transition in Strongly Nonlocal Systems}

\author{Mingsheng Tian}
\thanks{These authors contributed equally to this work.}
\affiliation{Department of Physics, The Pennsylvania State University, University Park, Pennsylvania, 16802, USA}
 \affiliation{State Key Laboratory of Artificial Microstructure and Mesoscopic Physics, School of Physics, Frontiers Science Center for Nano-optoelectronics, $\&$ Collaborative Innovation Center of Quantum Matter, Peking University, Beijing 100871, China}

\author{Kaiye Shi}
 \thanks{These authors contributed equally to this work.}
 \affiliation{State Key Laboratory of Artificial Microstructure and Mesoscopic Physics, School of Physics, Frontiers Science Center for Nano-optoelectronics, $\&$ Collaborative Innovation Center of Quantum Matter, Peking University, Beijing 100871, China}
\affiliation{School of Physics $\&$ Key Laboratory of Quantum State Construction and Manipulation (Ministry of Education), Renmin University of China, Beijing 100872, China}

\author{Feng-Xiao Sun}
\affiliation{State Key Laboratory of Artificial Microstructure and Mesoscopic Physics, School of Physics, Frontiers Science Center for Nano-optoelectronics, $\&$ Collaborative Innovation Center of Quantum Matter, Peking University, Beijing 100871, China}
\affiliation{State Key Laboratory of Information Photonics and Optical Communications, Beijing Key Laboratory of Information Metamaterials, Beijing Key Laboratory of Optical Quantum Information Network, $\&$ School of Physical Science and Technology, Beijing University of Posts and Telecommunications, Beijing 100876, China}

\author{Qiongyi He}
\email{qiongyihe@pku.edu.cn}
\affiliation{State Key Laboratory of Artificial Microstructure and Mesoscopic Physics, School of Physics, Frontiers Science Center for Nano-optoelectronics, $\&$ Collaborative Innovation Center of Quantum Matter, Peking University, Beijing 100871, China}
\affiliation{Collaborative Innovation Center of Extreme Optics, Shanxi University, Taiyuan 030006, China}

\author{Wei Zhang}
\email{wzhangl@ruc.edu.cn}
\affiliation{School of Physics $\&$ Key Laboratory of Quantum State Construction and Manipulation (Ministry of Education), Renmin University of China, Beijing 100872, China}
\affiliation{Beijing Academy of Quantum Information Sciences, Beijing 100193, China}


\begin{abstract}
The growing control of nonlocal couplings in synthetic platforms makes their emergent physics increasingly important. Here, we identify a class of fragmented eigenstates that are not extended over the whole system but confined to disconnected spatial regions, a phenomenon we call real-space fragmentation. These states arise in nonlocal systems with tunable long-range hopping over a characteristic radius. The single-particle spectrum features a three-band structure, with two side bands and a central band hosting distinct types of fragmented eigenstates. As the ratio between the system size and the hopping radius is varied, the fragmentation pattern of eigenstates remains stable between successive integer values of this ratio, but changes abruptly when the ratio crosses an integer, accompanied by a strong localization transition in disconnected regions. Many-body ground states constructed from these fragmented eigenstates exhibit an anomalous entanglement crossover from volume-law to logarithmic scaling, due to their spatially separated correlation patterns. These results reveal a nonlocal regime in which boundaries and long-range hopping jointly control spectral structure, real-space localization, and entanglement scaling.

\end{abstract}

\maketitle

The properties of conventional solid state systems can be mostly characterized by local Hamiltonians, owing to the suppression of long-range Coulomb interaction by screening. This observation lies at the heart of modern condensed matter physics, where electrons interacting with the surrounding neighborhood can be approximated by weakly coupled quasiparticles featuring an area law in entropic behavior~\cite{eisert-RevModPhys.82.277} and the existence of a local order parameter~\cite{LD1950}.
Extending the coupling range beyond nearest neighbors enriches the ground-state phase diagram of quantum many-body systems.
For example, adding next-nearest-neighbor and third-neighbor couplings produces frustrated spin models~\cite{diep2020frustrated}, where competing interactions enhance frustration and quantum fluctuations, enabling the exploration of quantum phase transitions among gaped and gapless spin liquids, valence bond solids, and a variety of magnetically ordered states~\cite{sandvik2010, Sheng-kagome-prb,zhu2015b-tri,he2015,gong2014-kagome}.
However, in real materials the relative strengths are largely fixed by microscopic structure and are difficult to tune systematically. 

Recent progress in synthetic quantum platforms has opened new opportunities to explore systems with controllable long-range couplings. Platforms such as Rydberg atom arrays~\cite{Saffman2010,chen2023-rydberg,Tian2025}, trapped ions~\cite{Monroe2021}, and dipolar molecules~\cite{Yan2013} naturally realize long-range interactions that decay algebraically with distance. 
Such power-law interactions can not only give rise to a richer variety of exotic quantum phases~\cite{yao2018b,Zeybek2023}, but also, when the exponent is smaller than the spatial dimension, lead to inherently nonlocal phenomena beyond the scope of short-range models~\cite{defenu2023-rmp}, including the breakdown of Lieb-Robinson bounds and violation of the entanglement area law~\cite{Hauke2013,Koffel2012,Eisert2013}.
More recently, programmable architectures---including cold atoms in cavities~\cite{wu2026,marsh2025,periwal2021,bentsen2019, Landig2016} and synthetic dimensions~\cite{meier2018a,chen2025a,chen2024-syn,kanungo2022a,huang2026,matt}, circuit lattices~\cite{blais2021-rmp,albert-prl2015-circuits}, photonic and mechanical platforms~\cite{madsen2022-nature-computation,sirota-Prl2020-mechanics,tian2023observation,anandwade2023-syn,wang2024a-syn}---have further enabled programmable coupling structures that transcend power-law decay.
These platforms open the possibility of realizing strongly nonlocal models in which the effective dimensionality, topology, or metric can deviate dramatically from the physical geometry of the system. Understanding the fundamental physics of such nonlocal systems is therefore an important direction for uncovering novel many-body quantum phenomena~\cite{minato2022,liu2019-prl,tan2021-np,kranzl2023-prx,sky2023} and for engineering highly correlated quantum states for quantum simulation and information processing~\cite{lagoin2026,defenu2023-rmp,gyongyosi2019,tian23pr,jozsa2003,vidal2003,zhan2026}.

\begin{figure*}[tb]
    \centering
    \includegraphics[width=1\linewidth]{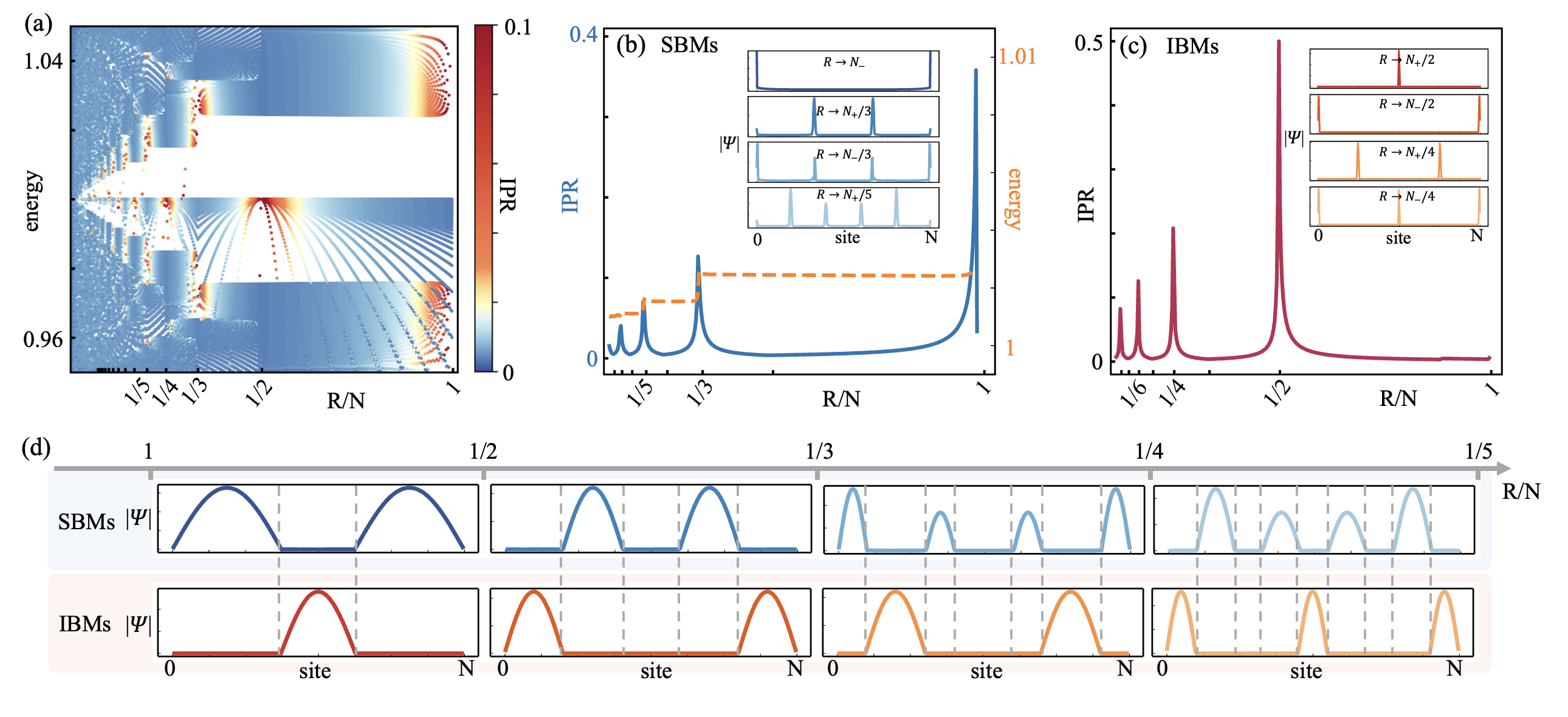}
\caption{
Single-particle spectra and wavefunction.
(a)~Single-particle energy spectra as a function of the coupling range $R$. 
The spectra split into three branches: upper and lower side-band modes (SBMs) with plateau-like energy structures, and intermediate-band modes (IBMs) that extend into the lower bands. 
The color indicates the inverse participation ratio (IPR) of the wavefunction. A larger IPR corresponds to stronger localization.
(b)~Minimum energy of the upper side-band modes (near the spectral gap) and the corresponding IPR, showing sharp transitions and enhanced localization at transition points where $N/R$ is odd.
(c)~IPR of the intermediate modes at $\lambda=t_1$ (upper bound of IBMs). 
Enhanced localization appears at transition points where $N/R$ is even.
Insets in (b) and (c) display real-space wavefunction distributions near the transition points, illustrating the multipartite localization transitions.
(d)~Real-space wavefunction profiles of SBMs and IBMs in different $R/N$ (far from the transition points), 
illustrating their confinement to distinct fragmented regions bounded by $kR$ and $N-kR$, with $k$ an integer between $1$ and $N/R$ (dashed vertical lines).
Parameters: From left to right we take $R/N\in[0.8, 0.4, 0.3, 0.23]$.
In all plots, we set
$\xi_1/N=25$ (slow decay), $\xi_2/N=0.025$ (fast decay), with system size $N=400$.
The hopping amplitudes are normalized as $t_1=1$.
}
    \label{fig1}
\end{figure*}

In this work, we show that tunable nonlocal hopping in a one-dimensional lattice produces real-space fragmented eigenstates. When the hopping radius is comparable to the system size, the eigenstates split into disconnected spatial regions rather than spreading over the full lattice. The resulting fragmented modes reorganize discretely as the ratio between the system size and hopping radius is varied, producing sharp spectral signatures and strong localization near the transition points. In many-body states, these fragmented modes generate spatially separated correlations and drive an anomalous entanglement transition from volume-law to logarithmic scaling.

{ In nonlocally coupled systems, an exchange coupling $J_{ij}$ between spins or oscillators transfers an excitation between sites $i$ and $j$, and thus acts as a nonlocal hopping term with amplitude $t_{ij}\propto J_{ij}$~\cite{supplementary}. In the following, we therefore consider a nonlocal hopping model as a starting point.}

{\it Tunable nonlocal model.---}{ We consider the Hamiltonian}
\begin{equation}\label{eqham}
    \hat H = -\sum_{j,\ell} (t_\ell \hat c^{\dagger}_j \hat c_{j+\ell} + \text{H.c.}),
\end{equation}
where $\hat{c}_j$ denotes the annihilation operator at site $j$, and the hopping amplitudes $t_{\ell}$ ($\ell \in \mathbb{N} $) feature a tunable long-range form characterized by an effective hopping radius $R$: \begin{equation}
\label{hopping}
t_\ell=
    \begin{cases}
        t_1e^{-(\ell-1)/\xi_1}, \,\, \ l\leq R;
        \\
        t_R e^{-(\ell-R)/\xi_2},   \ l>R.
    \end{cases}
\end{equation}
Here, $\xi_1$ is taken to be on the order of the system size $N$, ensuring $t_{\ell+1}/t_\ell \sim 1$ (slow decay) for $\ell< R$, while $\xi_2$ is chosen to be much smaller than $N$, so that hoppings beyond 
$R$ are strongly suppressed.
When $R/N\ll1$, this model is well described by Bloch theory. When the effective hopping range becomes comparable to the system size, however, the boundary conditions begin to matter. This effect is especially strong under open boundary conditions, where the boundaries can dominate the physics and the Bloch picture no longer applies. We therefore focus below on open boundary conditions and the corresponding non-Bloch description.

Figure~\ref{fig1}(a) shows the single-particle energy spectra of model~(\ref{eqham}) as a function of the hopping radius $R$. { Since $\hat H$ is quadratic, the spectra and eigenstates are obtained by exact numerical diagonalization of the $N\times N$ hopping matrix $h_{ij}=-t_{|i-j|}$ ($i\neq j$) with open boundaries.} Each eigenstate is represented by its energy, shown on the vertical axis, and its inverse participation ratio (IPR), $\sum_i |\Psi_i|^4$, encoded by color to characterize its degree of spatial localization.
In the short-range limit ($R/N\to0$), it consists of a single Bloch dispersive band. As $R$ increases toward the system scale, this band splits into a hallmark three-branch structure: two nearly symmetric side bands centered at energy
$t_1$, and an intermediate band whose eigenvalues cluster below $t_1$, partially overlapping the lower side band.
Notably, the spectral edges of the side bands form plateaus as functions of $R/N$. These plateaus are interrupted by abrupt jumps whenever $N/R$ crosses an odd integer. Accompanying these jumps, the eigenstates near the band edges become strongly localized. 
This is exemplified by the upper side band edge, shown in Fig.~\ref{fig1}(b), where both the energy and the IPR exhibit sharp discontinuities at the odd-integer transition points.
The spatial profiles of these states at the transitions reveal multiple, equally spaced density peaks, and the number of peaks changes discretely (e.g., from $m$ to $m+2$ for $N/R=2m-1$, $m\in \mathbb{N}$) across the transition [Fig.~\ref{fig1}(b) inset]. A similar strong localization occurs for intermediate-band eigenstates near energy $\lambda=t_1$ when $N/R$ is an even integer $2m$, where the wavefunction profile reorganizes from an $m$-partition to an ($m+1$)-partition pattern [Fig.~\ref{fig1}(c)].

\textit{Real-space fragmentation.}--- The plateau spectra and the strong localization transitions call for an explanation beyond conventional band theory. In particular, the persistence of the plateaus away from transition points suggests a stable structural property of the edge states near the band boundaries. In contrast, crossing a transition point causes a qualitative reorganization of the wavefunctions, reminiscent of a transition between distinct “phases.”
To uncover the origin of this structure, we examine the real-space distributions of the eigenstates. We find that both band families support many modes whose amplitudes reside on several disconnected spatial regions, which we term multipartite modes. The side bands and intermediate band host two distinct classes, which we call side-band modes (SBMs) and intermediate-band modes (IBMs), respectively. As illustrated in Fig.~\ref{fig1}(d), their wavefunctions are localized on disjoint intervals bounded by the real-space points $kR$ and $N-kR$, with $k$ an integer satisfying $1\le k\le N/R$.

\begin{figure}[tb]
    \centering
    \includegraphics[width=1\linewidth]{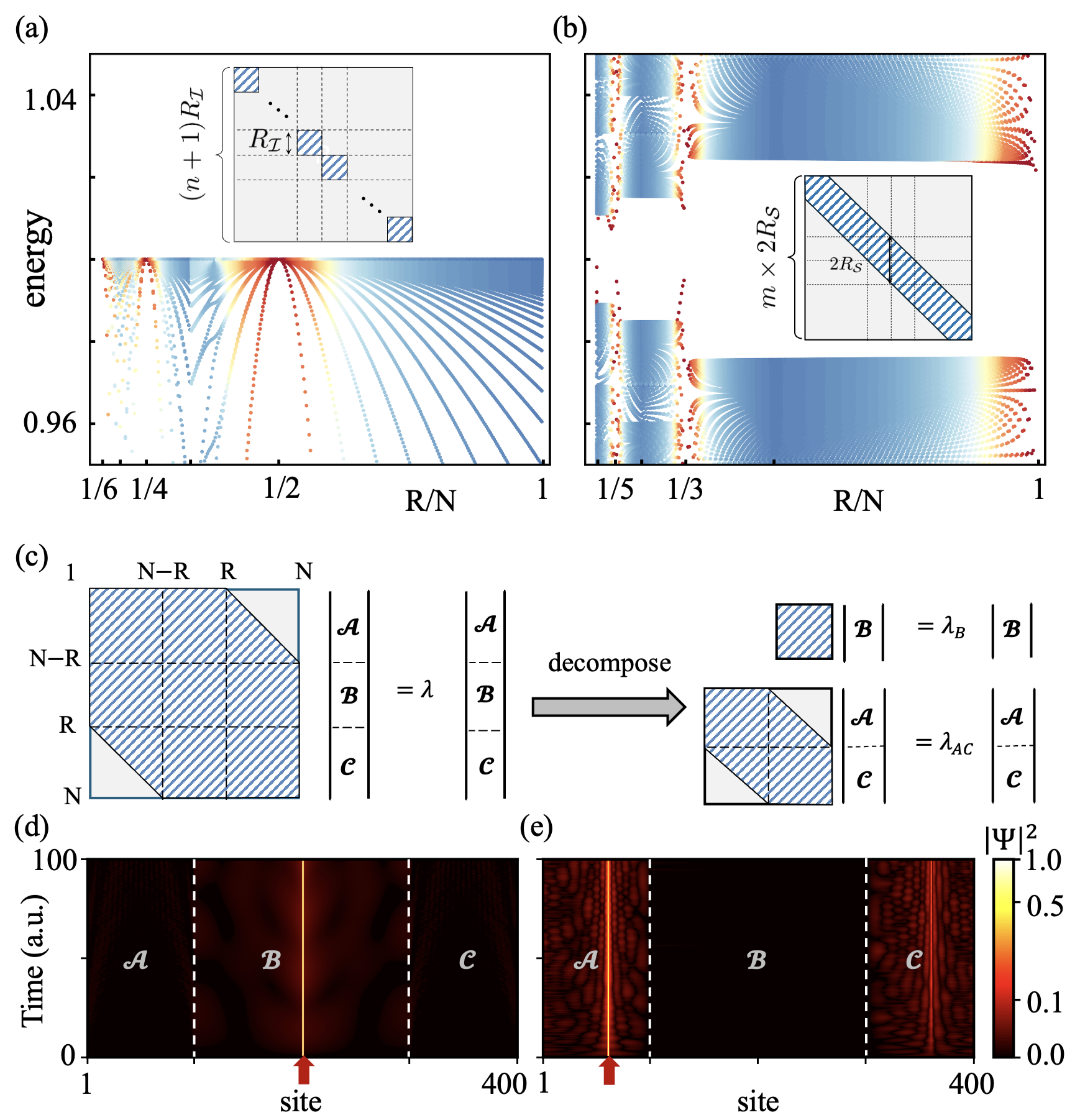}
\caption{ The spectra of the subspace Hamiltonian.
(a)~Energy spectra obtained from the projected Hamiltonian for IBMs.
(b)~Energy spectra obtained from the projected Hamiltonian for SBMs.
The insets show the projected Hamiltonian matrix structure when $1/[2(n+1)]<R/N<1/(2n)$ for (a) and $1/(2m+1)<R/N<1/(2m-1)$ for (b), respectively.
(c)~Schematic matrix representation of the system Hamiltonian and its block decomposition for $1/2<R/N<1$. 
The blue regions indicate nonzero off-diagonal matrix elements arising from hopping with $\ell<R$, while the grey regions represent matrix elements associated with $\ell>R$. 
(d,e)~Real-space wave-packet dynamics for $R/N$=0.75, characterized by $|\Psi(x,t)|^2$ with initial excitations (red arrows)  at $x_0 = 200$ (region ${\cal B}$) and $x_0 = 60$ (region ${\cal A}$). In all plots, the hopping strengths used are consistent with those in Fig.~\ref{fig1}.
}
    \label{fig2}
\end{figure}

Motivated by the spatial fragmentation, we introduce a subspace projection ansatz, which uses an effective Hamiltonian to describe IBMs and SBMs by projecting the full Hamiltonian onto the spatial subspaces ${\cal I}$ and ${\cal S}$. The structure of these subspaces is determined geometrically by the hopping range $R$.
Specifically, when $1/(2m+1)<R/N<1/(2m-1)$, the subspace ${\cal S}$ consists of $2m$ disconnected and equally spaced regions,
$
{\cal S}=\bigcup_{i=1}^{2m}{\cal S}_i,
$
where neighboring regions are separated by a distance $R$ (namely, the distance between the left boundaries of ${\cal S}_i$ and ${\cal S}_{i+1}$ is $R$). Similarly, for the intermediate-band subspace, when
$
1/[2(n+1)]<R/N<1/(2n),
$
we have
$
{\cal I}=\bigcup_{i=1}^{n+1}{\cal I}_i,
$
consisting of $n+1$ disconnected regions separated by $2R$.
Formally, the effective Hamiltonians can be written as
\begin{equation}
\label{ansatz}
\begin{aligned}
\hat H_{\cal I} &= \hat P_{\cal I}\hat H\hat P_{\cal I}, \qquad
\hat H_{\cal S} = \hat P_{\cal S}\hat H\hat P_{\cal S},
\end{aligned}
\end{equation}
where $\hat P_X=\sum_{j\in X}|j\rangle\langle j|$. Their spectra and IPRs are shown in Figs.~\ref{fig2}(a,b).
They reproduce the branches, plateau boundaries, and localization peaks of the full Hamiltonian in Fig.~\ref{fig1}(a).
The agreement identifies the real-space partition as the organizing mechanism.

The subspace ansatz [Eq. (\ref{ansatz})] elucidates the origin of the spectral plateaus.
The effective Hamiltonians $\hat{H}_{\cal S}$ and $\hat{H}_{\cal I}$ are dictated by the geometry of ${\cal S}$ and ${\cal I}$. Taking $1/2<R/N<1$ as an example, the chain is divided at points $R$ and $N-R$ into regions $\mathcal{A}=[1,N-R]$, $\mathcal{B}=[N-R,\,R]$ and $\mathcal{C}=[R,N]$, with ${\cal I}={\cal B}$ and ${\cal S}={\cal A}\bigcup{\cal C}$. 
The matrix structure of the relevant single-particle Hamiltonians is depicted in Fig.~\ref{fig2}(c), with blue areas denoting slow-decay hoppings ($\ell<R$) and grey areas representing fast-decay hoppings ($\ell>R$). Because region ${\cal B}$ is smaller than $R$, $H_{\cal B}$ contains only slow-decay hoppings.
For ${\cal S}={\cal A}\bigcup{\cal C}$, the two regions of size $N_{\cal AC}/2$ are separated by $R$, yielding an effective Hamiltonian with a renormalized hopping radius $R_{\cal AC}=N_{\cal AC}/2$.
The cases with $R/N<1/2$ are presented in the Supplemental Material (SM)~\cite{supplementary}.
For general SBMs, as shown in the inset of Fig.~\ref{fig2}(b), coupling exists only between adjacent regions, endowing $H_{\cal S}$ with an effective radius $R_{\cal S} = N_{\cal S}/(2m)$. This radius, and thus the spectrum, is stable until $m$ changes at odd-integer $N/R$, causing a spectral jump [Fig.~\ref{fig2}(b)]. For IBMs (${\cal I}=\bigcup_{i=1}^{n+1}{\cal I}_i$), the $2R$ spacing decouples the regions, making $H_{\cal I}$ block-diagonal as shown in the inset of Fig.~\ref{fig2}(a). Each block behaves like $H_{\cal B}$ with $R_\mathcal{I}=N_{I}/[2(n+1)]$. Remarkably, $H_{\cal B}$ is solvable exactly in the uniform limit $\xi_1 \to \infty$ (i.e., $t_\ell =t$ for $\ell<R$), where the eigenvalues $\lambda_{\mathcal B}(k)=-t\sum_{l=1}^{N_B-1}e^{ikl}$ form a flat band. A finite $\xi_1$ breaks this degeneracy but still maintains an upper bound at energy $t$ and host high density of states near the bound [Fig.~\ref{fig2}(a)].

The confinement of IBMs and SBMs to their respective subspaces indicates a strong localization at the transition points. Taking again $1/2<R/N<1$ as an example: the IBM region ${\cal B}$ has size ($2R-N$), which vanishes as $R\rightarrow N^+/2$, causing IBM localization; the SBM regions ${\cal A}$ ($\cal C$) have size $(N-R)$, which vanishes as $R\rightarrow N^-$, causing SBM localization.
For a general $1/(m+1)<R/N<1/m$, the size of a region ${\cal I}_i$ in ${\cal I}$ is [$(m+1)R-N$] or [$N-mR$], and that of ${\cal S}_i$ in ${\cal S}$ is [$N-mR$] or [$(m+1)R-N$], depending on whether $m$ is odd or even. These sizes vanish when $N/R$ is an even integer for ${\cal I}$, or an odd integer for ${\cal S}$, accounting for the alternating localization patterns seen in Fig.~\ref{fig2}(a,b).
To this point, the subspace ansatz (\ref{ansatz}) has successfully explained the plateaued structure of the side-band spectra, as well as the strong localization of SBMs (IBMs).

Real-space fragmentation can also be characterized by its wave-packet dynamics. For the example $1/2<R/N < 1$, as shown in Fig.~\ref{fig2}(d,e), a wave packet start from region $\mathcal B$ remains confined in this fragmented sector. By contrast, if starts from region $\mathcal A$, the wave packet propagates coherently between ${\cal A}$ and ${\cal C}$, with essentially no weight entering region ${\cal B}$. These dynamics directly visualize the fragmented subspace structure. Dynamical evolution for other $R$'s can be found in SM~\cite{supplementary}.

\begin{figure}[tb]
 	\centering
 	\includegraphics[width=1\linewidth]{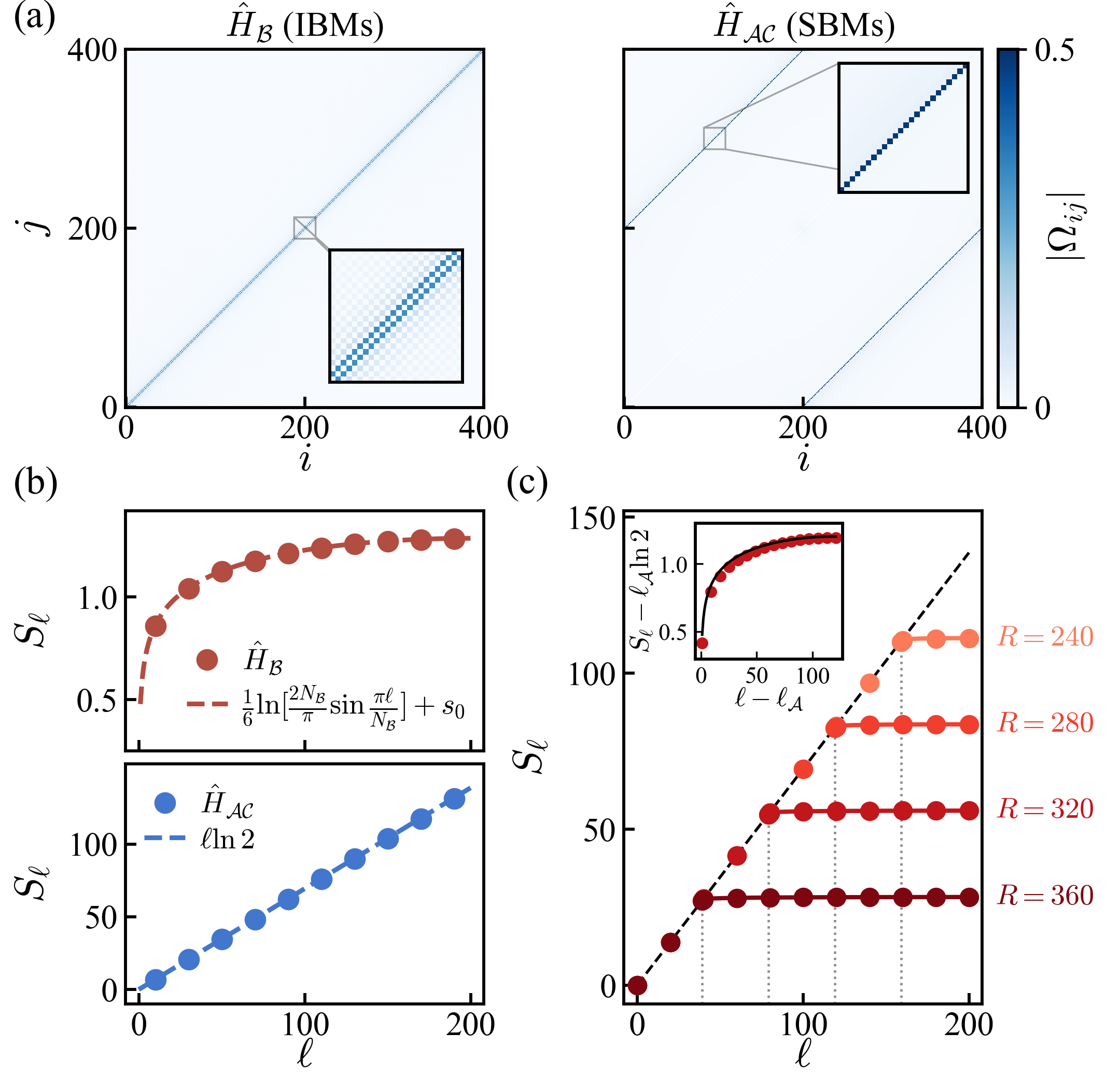}
 \caption{
Entanglement of many-body states.
{ (a)~Correlation matrices $|\Omega_{ij}|$ of the half-filled many-body states under the subspace Hamiltonians ${\hat H}_{\mathcal{B}}$ (all-to-all hopping, $R_{\mathcal B}/N_{\mathcal B}=1$) and ${\hat H}_{\mathcal{AC}}$ (half-range hopping, $R_{\mathcal{AC}}/N_{\mathcal{AC}}=1/2$), with the diagonal masked. The insets show magnified views. For ${\hat H}_{\mathcal{AC}}$, the correlations concentrate between sites $i$ and $(i+N_{\mathcal{AC}}/2)$.
(b)~Entanglement entropy of the two states in (a). Dashed lines: $\frac{1}{6}\ln[\frac{2N_{\mathcal B}}{\pi}\sin\frac{\pi\ell}{N_{\mathcal B}}]+s_0$ with the constant $s_0=0.363$ (top), and $\ell\ln 2$ (bottom).}
In (a) and (b), we consider half-filled many-body states with fixed subspace dimension $N_{\mathcal{B(AC)}}=400$.
(c)~Entanglement entropy of the half-filled many-body state of the full Hamiltonian (\ref{eqham}) with $N=400$ { and $R=240,280,320,360$, i.e., $R/N=0.6,0.7,0.8,0.9$. Dashed line: $\ell\ln 2$. Solid lines: $\ell_{\mathcal A}\ln 2+\frac{1}{6}\ln[\frac{2N_{\mathcal B}}{\pi}\sin\frac{\pi(\ell-\ell_{\mathcal A})}{N_{\mathcal B}}]+s_0$, with $\ell_{\mathcal A}=N-R-1$, $N_{\mathcal B}=N-2\ell_{\mathcal A}$, and the same $s_0$. Dotted lines mark the turning points $\ell=\ell_{\mathcal A}$. The inset shows the logarithmic regime for $R=320$; the data lie slightly below the solid line (by less than $0.07$) owing to the coupling between the two sectors.}
In all plots, the hopping strengths are the same as in Fig.~\ref{fig1}.
}
\label{fig3}
\end{figure}

{\it Anomalous entanglement of many-body states.---}The multipartite spatial structure of the single-particle modes directly governs the entanglement properties of the half-filled many-body state, defined as the Fermi sea obtained by populating the lowest $N/2$ single-particle eigenstates. To quantify this, we compute the von Neumann entanglement entropy $S_\ell$ for a subsystem $\ell$ from the single-particle correlation matrix $\Omega_L$ using the standard formula $S_\ell = -{\rm Tr}_\ell\left[\Omega_\ell \ln \Omega_\ell + (1-\Omega_\ell)\ln (1-\Omega_\ell)\right]$~\cite{peschel2009-JOPA-entropy,chang-prr2020-entropy,surace-scipost-2022-entropy,supplementary}.
In contrast to short-range systems ($R/N\rightarrow 0$), where conformal field theory predicts a logarithmic scaling~\cite{Calabrese_2004}, the strong nonlocal regime ($R\sim N$) reveals a striking feature: 
$S_\ell$ changes nonanalytically when the subsystem boundary crosses the partition points $kR$ and $N-kR$.
This behavior stems from the competing correlations hosted by the IBM and SBM subspaces. As evidence, we analyze the representative case $1/2<R/N<1$.
The effective IBM Hamiltonian ${\hat H}_{\cal I} = {\hat H}_{\cal B}$ gives a gapless half-filled state with { correlations concentrated near the diagonal [Fig.~\ref{fig3}(a)] and} logarithmic $S_\ell${ , which follows the conformal form with coefficient $1/6$~\cite{Calabrese_2004}} [Fig.~\ref{fig3}{ (b)}].
In contrast, the SBM state described by ${\hat H}_{\cal S} = {\hat H}_{\cal AC}$ (with effective half-range hopping) supports strong nonlocal correlations between sites $i$ and $(i+N_{\cal AC}/2)$, resulting in volume-law entanglement scaling [Fig.~\ref{fig3}(b)]. The enhanced correlation can be resolved from the { correlation matrix $|\Omega_{ij}|$ in Fig.~\ref{fig3}(a), which also gives the density correlator $C_{ij}=-|\Omega_{ij}|^2$~\cite{supplementary}.} 
{ The entropy follows $S_\ell\simeq\ell\ln 2$, where $\ln 2$ is the maximal entropy per site of spinless fermions. Each site $i$ forms a nearly maximally entangled pair with its partner at $i+N_{\cal AC}/2$, so every site added to the subsystem cuts one pair. The state is thus of the same type as the rainbow states~\cite{vitagliano2010,ramirez2015,langlett2022}, with the concentric pairs replaced by pairs at a fixed distance~\cite{supplementary}.}
The half-filled state of the full Hamiltonian contains both IBM and SBM components and therefore exhibits a hybrid scaling: as the subsystem expands, $S_\ell$ transitions from volume-law (dominated by SBMs) to logarithmic (dominated by IBMs) upon crossing partition boundaries, as shown in Fig.~\ref{fig3}(c).  This behavior directly maps the real-space fragmentation of the single-particle Hilbert space onto the many-body entanglement structure.
{For $R<N/2$ the behavior is similar, but the correlations connect several sites at positions $x+mR$ with integer $m$~\cite{supplementary}.}

{\it Conclusion.---}
We have shown that a one-dimensional lattice with tunable long-range hopping supports real-space fragmented eigenstates. When the hopping radius \(R\) becomes comparable to the system size \(N\), the single-particle spectrum separates into two side bands and an intermediate band. The corresponding eigenstates occupy disconnected spatial regions rather than the whole chain. By varying the hopping range, these regions reorganize at integer values of \(N/R\), producing sharp spectral jumps and strong localization near the transition points. This real-space fragmentation is distinct from many-body Hilbert-space fragmentation caused by dynamical constraints~\cite{Moudgalya2022}. When fragmented modes from different sectors are populated in a many-body state, their spatially separated correlations lead to an anomalous entanglement crossover from volume-law to logarithmic scaling.

The mechanism does not rely on the precise hopping profile used in Eq.~(\ref{hopping}). As shown in SM~\cite{supplementary}, similar behavior persists as long as the hopping decays rapidly beyond radius $R$. The single-particle phenomena can be realized directly in particle-conserving hopping models and coupled oscillator arrays. It can also be mapped to spin systems: the single-excitation sector of a long-range XY model maps exactly to Eq.~(\ref{eqham}), while dilute-excitation or strongly polarized regimes can realize the same nonlocal hopping physics as an effective description. Programmable atomic~\cite{wu2026,marsh2025,periwal2021,bentsen2019,Landig2016,meier2018a,chen2025a}, photonic~\cite{madsen2022-nature-computation,albert-prl2015-circuits}, and mechanical platforms~\cite{sirota-Prl2020-mechanics,tian2023observation,anandwade2023-syn} with tunable long-range couplings therefore provide natural settings to observe these effects~\cite{wu2026,lagoin2026,periwal2021,chen2025a,madsen2022-nature-computation,sirota-Prl2020-mechanics,tian2023observation,anandwade2023-syn}. In SM~\cite{supplementary}, we give a concrete mechanical-metamaterial implementation, where real-time dynamics directly reveal the spatial fragmentation of the modes.
Overall, our work identifies a new class of real-space fragmented modes in nonlocal lattices, suggesting a pathway to design tunable spatial structures for exploring novel phenomena in programmable simulators.

\indent 

We acknowledge the helpful discussions with Bryce Gadway, Zhen Bi, Xiarui Zhan, and Jiachen Shi. This work is supported by the National Natural Science Foundation of China (Grants No. 12125402,
No. 12534016, No. 92265208, No. 12074428, No. 12474256, and No. 12504585), Beijing Natural Science Foundation (Grant No. Z240007, No. IS25045), Quantum Science and Technology-National Science and Technology Major Project (Grants No. 2024ZD0302401 and No. 2025ZD0301000), and the National Key R\&D Program of China (Grant No. 2022YFA1405300).  
K.S. acknowledges the China Postdoctoral Science Foundation (Grant No. 2025M783357).
F.S. acknowledges support from the Fundamental Research Funds for the Central Universities (Grant No. 539926010).

\bibliography{biblio}

\end{document}


\title{Supplemental Material for ``Real-Space Fragmentation and Entanglement Transition in Strongly Nonlocal Systems''}

\author{Mingsheng Tian}
\thanks{These authors contributed equally to this work.}
\affiliation{Department of Physics, The Pennsylvania State University, University Park, Pennsylvania, 16802, USA}
 \affiliation{State Key Laboratory of Artificial Microstructure and Mesoscopic Physics, School of Physics, Frontiers Science Center for Nano-optoelectronics, $\&$ Collaborative Innovation Center of Quantum Matter, Peking University, Beijing 100871, China}

\author{Kaiye Shi}
 \thanks{These authors contributed equally to this work.}
 \affiliation{State Key Laboratory of Artificial Microstructure and Mesoscopic Physics, School of Physics, Frontiers Science Center for Nano-optoelectronics, $\&$ Collaborative Innovation Center of Quantum Matter, Peking University, Beijing 100871, China}
\affiliation{School of Physics $\&$ Key Laboratory of Quantum State Construction and Manipulation (Ministry of Education), Renmin University of China, Beijing 100872, China}

\author{Feng-Xiao Sun}
\affiliation{State Key Laboratory of Artificial Microstructure and Mesoscopic Physics, School of Physics, Frontiers Science Center for Nano-optoelectronics, $\&$ Collaborative Innovation Center of Quantum Matter, Peking University, Beijing 100871, China}
\affiliation{State Key Laboratory of Information Photonics and Optical Communications, Beijing Key Laboratory of Information Metamaterials, $\&$ School of Physical Science and Technology, Beijing University of Posts and Telecommunications, Beijing 100876, China}

\author{Qiongyi He}
\email{qiongyihe@pku.edu.cn}
\affiliation{State Key Laboratory of Artificial Microstructure and Mesoscopic Physics, School of Physics, Frontiers Science Center for Nano-optoelectronics, $\&$ Collaborative Innovation Center of Quantum Matter, Peking University, Beijing 100871, China}
\affiliation{Collaborative Innovation Center of Extreme Optics, Shanxi University, Taiyuan 030006, China}

\author{Wei Zhang}
\email{wzhangl@ruc.edu.cn}
\affiliation{School of Physics $\&$ Key Laboratory of Quantum State Construction and Manipulation (Ministry of Education), Renmin University of China, Beijing 100872, China}
\affiliation{Beijing Academy of Quantum Information Sciences, Beijing 100193, China}
 
\maketitle
\tableofcontents

\section{Validity of the real-space fragmentation picture}

In the main text, we show that a hopping profile with a characteristic range $R$ partitions an open chain through the points $kR$ and $N-kR$. The exponential profile used there is one realization of this structure, but the mechanism does not rely on its detailed functional form. What is essential is the coexistence of two distance regimes, where $t_\ell$ exhibits distinct behavior---a relatively slow decay for $\ell<R$ and a rapid decay for $\ell>R$.
This separation allows the single-particle Hamiltonian to be projected onto two geometrically defined subspaces: the intermediate-band subspace ${\cal I}$ and the side-band subspace ${\cal S}$.
We first discuss the ideal cutoff limit, where the projected-subspace picture explains the side-band spectral plateaus and the intermediate-band degeneracy, and then show that these spectral-edge plateaus remain robust under exponential and power-law deformations of the hopping profile.
Finally, we clarify the limitation of the projection: it does not describe the full spectrum, but it captures the eigenstates near the spectral boundaries, which are precisely the states controlling the plateau structure of the full Hamiltonian.

\begin{figure}[tb]
    \centering
    \includegraphics[width=1\linewidth]{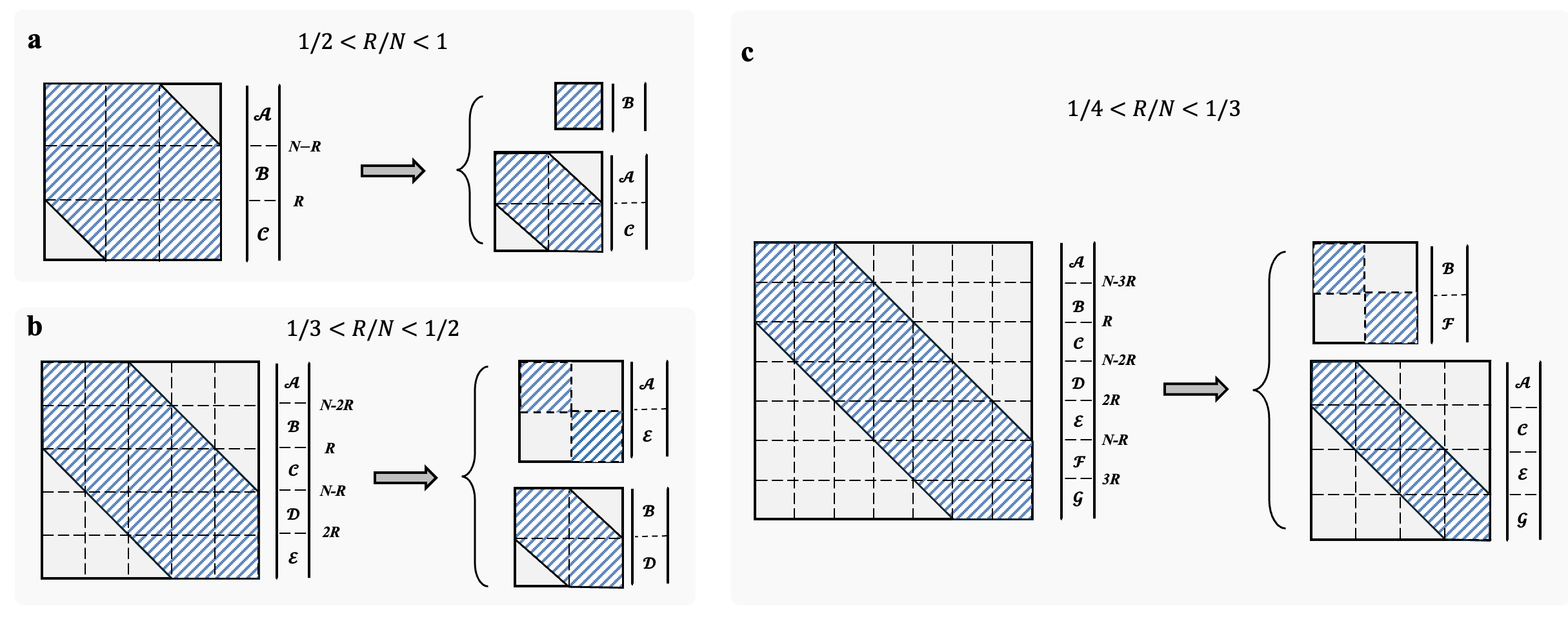}
    \caption{
Schematic matrix representation of the Hamiltonian for $R> N/2$ (a), $1/3<R/N<1/2$ (b), and $1/4<R/N<1/3$ (c). 
In each case, the effective Hamiltonians for the IBMs (top) and SBMs (bottom) are obtained by decomposing the full Hamiltonian matrix into corresponding subblocks.
    }
    \label{figs1}
\end{figure}

\subsection{Ideal cutoff model}

The ideal representative of the above class is
\begin{equation}
\hat{H}
=
-t\sum_{\ell=1}^{R}\sum_{j=1}^{N-\ell}
\left(
\hat{c}_{j}^{\dagger}\hat{c}_{j+\ell}
+\mathrm{H.c.}
\right),
\label{eq:ideal_cutoff}
\end{equation}
or equivalently $t_\ell=t$ for $\ell\le R$ and $t_\ell=0$ for $\ell>R$. 
For fixed $R$, the nonzero matrix elements are those with site separation $|i-j|\le R$, forming the blue off-diagonal regions in Fig.~\ref{figs1}. 
Under open boundary conditions, this hopping radius selects the partition points $kR$ and $N-kR$. Projecting the Hamiltonian onto the corresponding spatial sectors gives the effective IBM and SBM Hamiltonians, $H_{\cal I}$ and $H_{\cal S}$, respectively.

The IBM Hamiltonian $H_{\cal I}$ is block diagonal,
\begin{equation}
    H_{\cal I}
    =
    h_{\cal I}\oplus h_{\cal I}\oplus\cdots\oplus h_{\cal I},
\end{equation}
because the IBM subspace ${\cal I}$ consists of spatial regions separated by $2R$. The number of blocks, $m_{\cal I}$, is the number of disconnected regions composing ${\cal I}$. For $m_{\cal I}=1$, one has $R/N>1/2$; for $m_{\cal I}\ge2$,
\begin{equation}
    \frac{1}{2m_{\cal I}}
    <
    \frac{R}{N}
    <
    \frac{1}{2(m_{\cal I}-1)} .
\end{equation}
Each block is an all-to-all hopping matrix,
\begin{equation}
    h_{\cal I}=-t
    \begin{pmatrix}
    0 & 1 & \cdots & 1\\
    1 & 0 & \cdots & 1\\
    \vdots & \vdots & \ddots & \vdots\\
    1 & 1 & \cdots & 0
    \end{pmatrix}.
\end{equation}
For a block of size $N_{\cal I}/m_{\cal I}$, this matrix has one symmetric eigenstate with energy $-t(N_{\cal I}/m_{\cal I}-1)$ and
$N_{\cal I}/m_{\cal I}-1$ orthogonal eigenstates with the degenerate energy
\begin{equation}
    \lambda_{\cal I}=t .
\end{equation}
Thus the ideal IBM sector produces a flat band at $\lambda=t$.

By contrast, the SBM regions remain coupled through adjacent regions separated by $R$, so $H_{\cal S}$ is not block diagonal. Instead, it has the same geometric form as the original Hamiltonian, but with a renormalized effective hopping radius
\begin{equation}
    R_{\cal S}=\frac{N_{\cal S}}{m_{\cal S}},
\end{equation}
where $m_{\cal S}$ is the number of disconnected regions composing ${\cal S}$. For example, $m_{\cal S}=2$ and $R_{\cal S}=N_{\cal S}/2$ for $1/3<R/N<1$, whereas $m_{\cal S}=4$ and $R_{\cal S}=N_{\cal S}/4$ for $1/5<R/N<1/3$, as illustrated in Fig.~\ref{figs1}. Since $m_{\cal S}$ changes only when $N/R$ crosses an odd integer, the connectivity pattern of $H_{\cal S}$ remains unchanged within each such interval. This explains the
plateau-like side-band edges and their jumps at odd integer values of $N/R$.

\subsection{Robustness analysis}

We now examine how the projected Hamiltonians change away from the ideal cutoff limit. Two perturbations are considered: an exponential tail for $\ell>R$, and a power-law hopping profile for $\ell<R$.

\subsubsection{Effects of tails for $\ell>R$}

\begin{figure}
\centering
\includegraphics[width=0.9\linewidth]{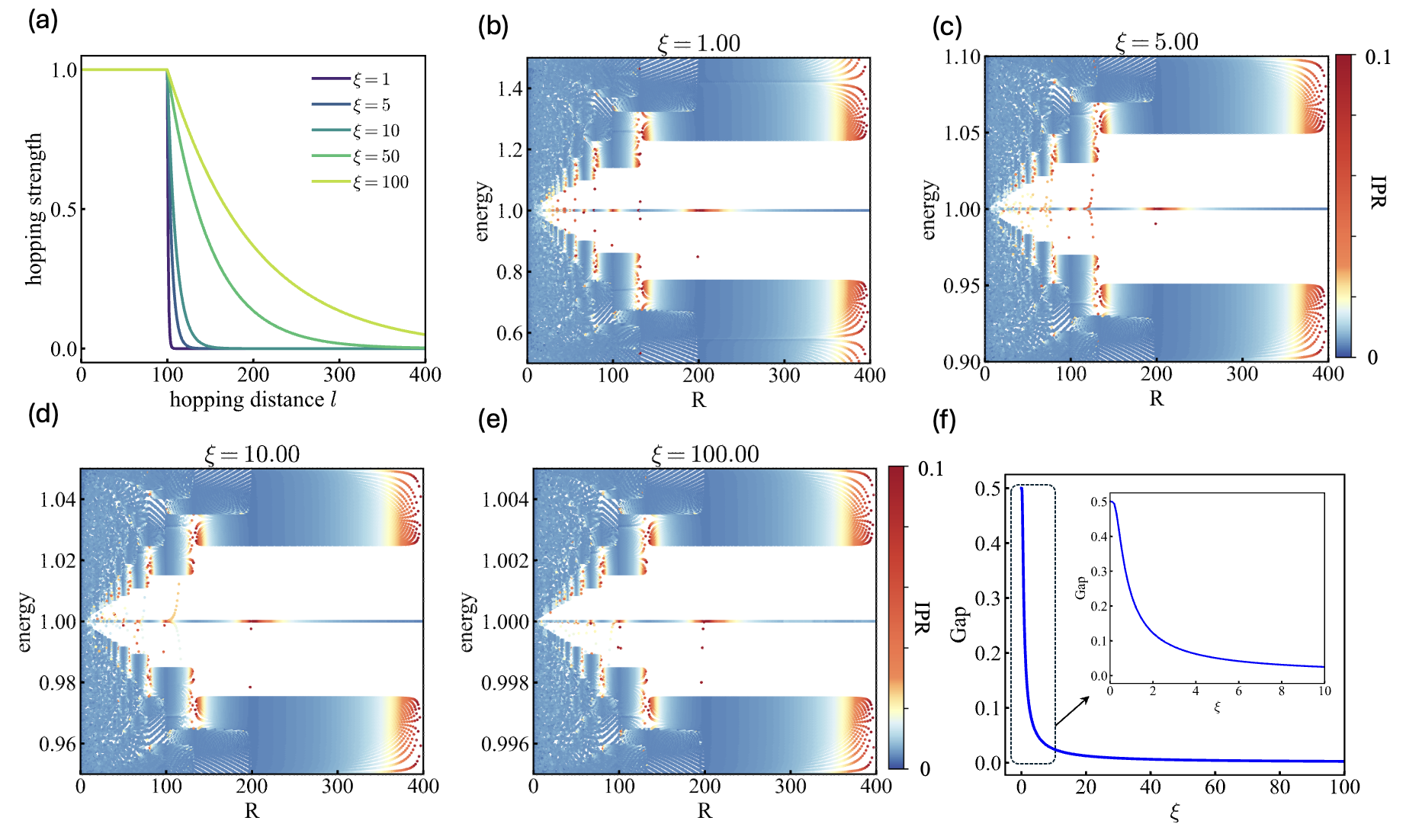}
\caption{Constant hopping with an exponential (smeared) cutoff.
(a) Hopping profile $t_l$ versus distance $l$ for different decay lengths $\xi$.
(b)–(e) Single-particle energy spectra as a function of $R$ for different $\xi$.
(f) Energy gap between the intermediate-band modes (IBMs) and the upper local side-band modes (SBMs) at $R=300$ as a function of $\xi$. Here $N=400$.}
\label{fig_xi}
\end{figure}

We first consider
\begin{equation}
t_\ell =
\begin{cases}
t, & 0<\ell\le R,\\
t e^{-(\ell-R)/\xi}, & \ell>R .
\end{cases}
\label{eq:tail}
\end{equation}
Since the hopping inside $\ell<R$ remains uniform, the IBM block
$h_{\cal I}$ keeps its all-to-all form. Therefore the central flat band near $\lambda=t$ is preserved. The exponential tail mainly modifies $H_{\cal S}$ by adding weak longer-distance couplings between the projected SBM regions. These couplings quantitatively renormalize the side-band edges and reduce the gap between the side bands and the intermediate band, as shown in Fig.~\ref{fig_xi}. Nevertheless, the partition itself remains unchanged as long as $N/R$ does not cross the corresponding reconstruction points, so the plateau-like side-band edges persist.

\subsubsection{Effects of nonuniform hopping for $\ell<R$}

We next consider a sharp cutoff with a power-law profile inside the range $R$ (while we use exponential decay for $\ell<R$ in main text, here we use a power-law profile as a representative test to show that the effect is not tied to the uniform hopping profile),
\begin{equation}
t_\ell =
\begin{cases}
t\ell^{-\alpha}, & 0<\ell\le R,\\
0, & \ell>R .
\end{cases}
\label{eq:powerlaw}
\end{equation}
The exact degeneracy of the IBM band is then lifted, because each IBM block is no longer an equal-amplitude all-to-all matrix. In the large-block limit, $h_{\cal I}$ becomes a symmetric Toeplitz matrix,
\begin{equation}
    (h_{\cal I})_{ij}
    =
    \begin{cases}
    -t/|i-j|^\alpha, & i\ne j,\\
    0, & i=j .
    \end{cases}
\end{equation}
Its symbol is
\begin{equation}
    f_\alpha(\theta)
    =
    -2t\sum_{r=1}^{\infty}\frac{\cos(r\theta)}{r^\alpha}
    =
    -2t\,\mathrm{Re}\,\mathrm{Li}_{\alpha}(e^{i\theta}).
\end{equation}
For $0<\alpha\le1$, the lower edge is singular in the thermodynamic limit, whereas the upper edge is controlled by $\theta=\pi$:
\begin{equation}
    \lambda_{\cal I}^{\max}
    =
    f_\alpha(\pi)
    =
    2t\eta(\alpha)
    \simeq
    t\left[
    1+\alpha\ln\left(\frac{\pi}{2}\right)
    \right],
\end{equation}
where $\eta(\alpha)$ is the Dirichlet eta function. Thus, although the intermediate band is no longer exactly degenerate for $\alpha>0$, its upper boundary remains close to the ideal value $\lambda=t$, consistent with Fig.~\ref{fig_alpha}.

The same Toeplitz-symbol argument also applies to the exponential hopping used in the main text. Inside each IBM block,
$(h_{\cal I})_{ij}\simeq -t e^{-(|i-j|-1)/\xi_1}$ for $i\ne j$, whose symbol is
\begin{equation}
    f_{\xi_1}(\theta)
    =
    -2t\,\mathrm{Re}
    \left[
    \frac{e^{i\theta}}{1-e^{-1/\xi_1}e^{i\theta}}
    \right].
\end{equation}
The upper edge is
\begin{equation}
    \lambda_{\cal I}^{\max}
    =
    f_{\xi_1}(\pi)
    =
    \frac{2t}{1+e^{-1/\xi_1}}
    \simeq
    t\left(1+\frac{1}{2\xi_1}\right),
\end{equation}
which remains close to $t$ when $\xi_1$ is large, as in the main-text calculations.

For the side bands, changing the hopping profile modifies the matrix elements of $H_{\cal S}$ but not its connectivity pattern within a fixed interval of $N/R$. Therefore the side-band edges remain plateau-like and jump only when the SBM partition is reconstructed at odd integer values of $N/R$. Increasing
$\alpha$ weakens long-distance hopping within the projected SBM Hamiltonian, renormalizes the side-band edges, and gradually closes the gap. In the limit $\alpha\to\infty$, only nearest-neighbor hopping survives; the system crosses over to an ordinary short-range chain described by Bloch theory, with a single dispersive band and no multipartite-induced gap structure.

\subsection{Validity of the projected Hamiltonians}

The projected Hamiltonians $H_{\cal I}$ and $H_{\cal S}$ are effective descriptions of the multipartite eigenstates, but they are not meant to describe every eigenstate of the original Hamiltonian. If the subspace ansatz holds, the localization of IBMs and SBMs follows directly from geometry: the sizes of the corresponding projected regions depend on $N/R$ and become minimal at even integer values of $N/R$ for IBMs and at odd integer values for SBMs. The wavefunctions are therefore expected to become strongly localized near these commensurate points.

\begin{figure}
\centering
\includegraphics[width=0.9\linewidth]{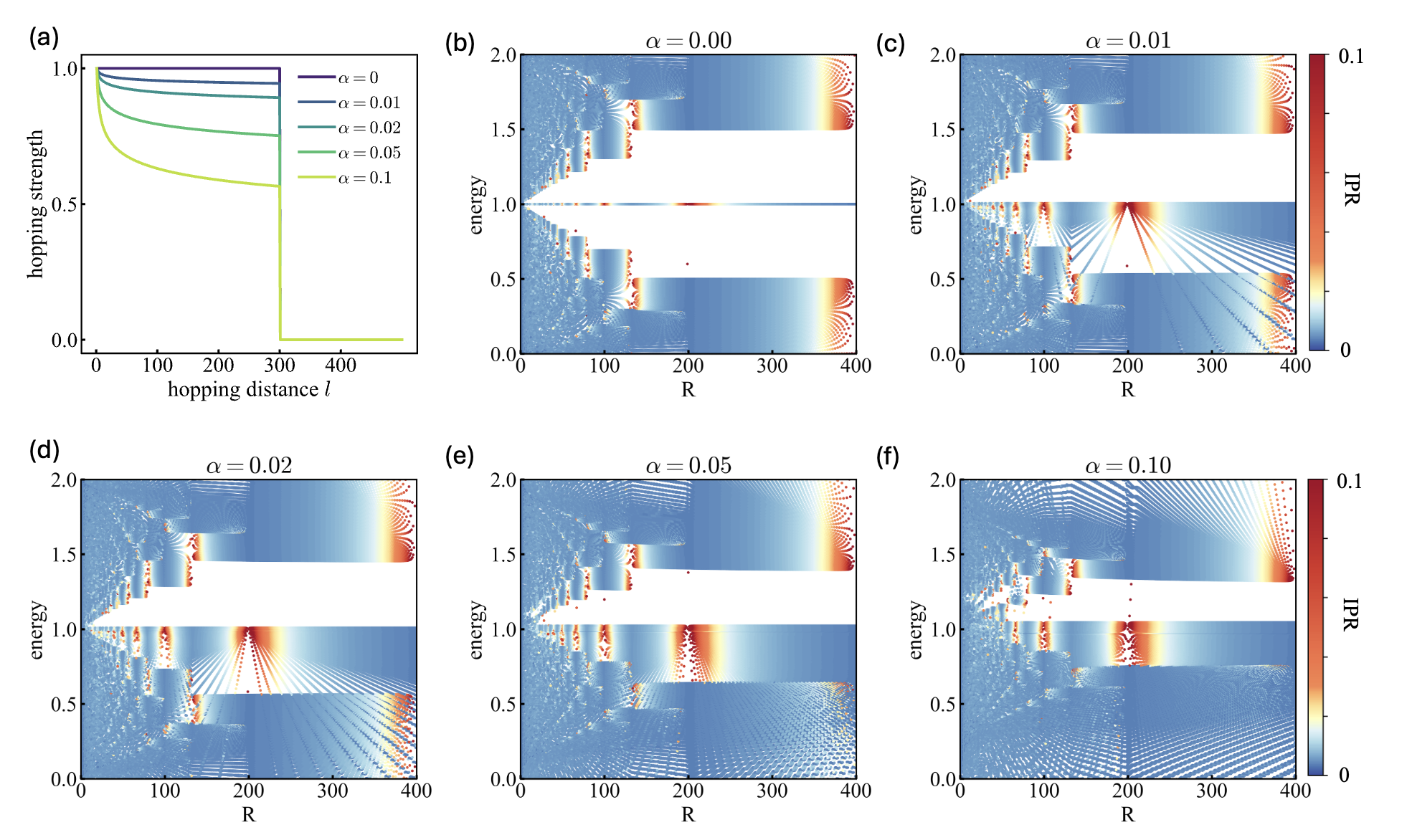}
\caption{Energy spectra for a power-law hopping strength with a sharp cutoff.
(a) Hopping strength $t_l = l^{-\alpha}$ for $l \le R$ and $0$ otherwise.
(b)–(f) Energy spectra versus $R$ for increasing $\alpha$.
Here $N=400$.}
\label{fig_alpha}
\end{figure}

We test this expectation using the inverse participation ratio (IPR) in Figs.~\ref{fig_xi} and \ref{fig_alpha}. The numerical results show that, for both the side bands and the intermediate band, the strongly localized states appear near spectral boundaries. For the side bands, an internal boundary can be identified in the spectrum: states close to the outer side-band edges are well captured by $H_{\cal S}$, while states deeper inside the band gradually depart from the projected-subspace description. For the intermediate band, when its eigenvalues overlap with the lower side band, the corresponding eigenstates no longer exhibit the even-integer localization expected for ideal IBMs, as shown in Fig.~\ref{fig_alpha}.

Thus, the subspace ansatz has a controlled but limited range of validity. It captures a broad set of eigenstates near the relevant spectral boundaries, where the multipartite structure is most sharply defined. This is precisely why the projected Hamiltonians successfully predict the plateau-like spectral edges and their discontinuous jumps in the full Hamiltonian.

\section{Derivation of von Neumann entropy for free-particle ground states}
The Hamiltonian discussed in our work can be written in a quadratic form of $\hat H=\sum_{i j} \phi_i^{\dagger} {H}_{i j} \phi_j$, where the $i$th-site fermionic operators $\phi_i$'s and $\phi_i^{\dagger}$'s satisfy $\phi_i^{\dagger}\ket{0}=\ket{i}$ and the anti-commutation relation $\{\phi_i, \phi_j^{\dagger}\}=\delta_{i j}$, the single-particle Hamiltonian takes the form $H=$ $\sum_\alpha \epsilon_\alpha\left|E_\alpha\right\rangle\left\langle E_\alpha\right|$ with eigenvalues $\epsilon_\alpha$ and eigenstates $| E_\alpha \rangle$. With that, we get
\begin{equation}
    \hat H=\sum_\alpha \epsilon_\alpha \sum_i\left(E_{\alpha i} \phi_i\right)^{\dagger} \sum_j\left(E_{\alpha j} \phi_j\right)=\sum_\alpha \epsilon_\alpha \psi_{E \alpha}^{\dagger} \psi_{E \alpha},
\end{equation}
where $E_{\alpha i}=\langle E_\alpha|i\rangle$, $\psi_{E \alpha}^{\dagger}$ is the creation operator of single-particle state $\left|E_\alpha\right\rangle=\psi_{E \alpha}^{\dagger}|0\rangle$, $\psi_{E \alpha}$ is the corresponding annihilation operator, both satisfying the anti-commutation relation $\{\psi_{E \alpha}, \psi_{E \beta}^{\dagger}\}=\delta_{\alpha \beta}$. 

A many-body state can be constructed by acting on the vacuum with a set of fermionic creation operators $\left|G\right\rangle=\prod_{\beta \in \text { occ. }} \psi_{E \beta}^{\dagger}|0\rangle$, which satisfies $\hat H\left|G\right\rangle=\sum_\alpha \epsilon_\alpha \psi_{E \alpha}^{\dagger} \psi_{E \alpha} \prod_{\beta \in \text { occ. }} \psi_{E \beta}^{\dagger}|0\rangle=\sum_{\beta \in \text { occ. }} \epsilon_\beta\left|G\right\rangle$. With generalized notion of density matrix, we can introduce measures of quantum entanglement by partitioning the total system into two partitions, namely the subsystem $A$ and ``environment" $E$, and then taking the partial trace over subsystem $E$, leaing to $\rho_A=\operatorname{Tr}_E \rho$ with $\rho=\left|G\right\rangle \left\langle G\right|$. Next, we discuss the spectrum of the generalized reduced density matrix $\rho_A$, and the entanglement entropy defined later.

The reduced density matrix of the subsystem can be written in a Gaussian form~\cite{peschel2009-JOPA-entropy,chang-prr2020-entropy}, 
\begin{equation}\label{seqrho}
    \rho_A=\frac{1}{\mathcal{N}} e^{-\mathcal{H}^A},
\end{equation}
where 
$\mathcal{N}$ is the normalizing constant that guarantees 
$\operatorname{tr}\rho_A=1$, and
$\mathcal{H}^A$ refers to the entanglement Hamiltonian. The correlation matrix of subsystem $A$ is
defined as
\begin{equation}
    \Omega^{A}_{i j}=\operatorname{Tr} (\rho_A \phi_i^{\dagger} \phi_j), 
\end{equation}
where $i,j$ belong to subsystem $A$. One can simultaneously diagonalize $\Omega^A_{i j}$ and $\mathcal{H}^A$ to find $\Omega^A=\frac{e^{-\mathcal{H}^A}}{1+e^{-\mathcal{H}^A}}$. Thus, we obtain
 \begin{equation}\label{seqcorr}
     \mathcal{H}^A=\ln \left[\left(1-\Omega^A\right) / \Omega^A\right].
 \end{equation}
 By substituting Eqs.~(\ref{seqrho}) and (\ref{seqcorr}), the entanglement entropy can be rewritten as
 \begin{equation}
\begin{aligned}
S_A= & -\operatorname{Tr}_A \rho_A \ln \rho_A=-\operatorname{Tr}_A\left( \frac{e^{-\mathcal{H}^A}}{1+e^{-\mathcal{H}^A}} \ln \frac{e^{-\mathcal{H}^A}}{1+e^{-\mathcal{H}^A}} +\frac{1}{1+e^{-\mathcal{H}^A}} \ln \frac{1}{1+e^{-\mathcal{H}^A}}\right) \\
= & -\operatorname{Tr}_A\left[\Omega^A \ln \Omega^A+(1-\Omega^A) \ln (1-\Omega^A)\right].
\end{aligned}
 \end{equation}
Since the operators $\phi^{\dagger}_{i}$ and $\phi_{j}$ act entirely on the subsystem $A$, we have $\mathrm{Tr}(\rho \phi^{\dagger}_{i} \phi_{j}) = \mathrm{Tr}_A(\rho_A \phi^{\dagger}_{i} \phi_{j})$. Then $\Omega^A$ can be obtained by truncating the correlation matrix $\Omega_{ij}=\text{Tr}(\rho \phi_i^{\dagger} \phi_j)$ of the entire system. The correlation matrix $\Omega$ can be expressed by the eigenvectors as
\begin{equation}\label{seq26}
    \begin{aligned}
\Omega_{i j} & =\left\langle G\left|\phi_i^{\dagger} \phi_j\right| G\right\rangle 
\\
& =\left\langle 0\left|\prod_{\alpha \in \text { occ. }}\left(\sum_{i'} E_{\alpha i^{\prime}} \phi_{i'}\right) \phi_i^{\dagger} \phi_j \prod_{\beta \in \text{occ.}}\left(\sum_{j'} E_{\beta j^{\prime}}^{*} \phi_{j'}^{\dagger}\right)\right| 0\right\rangle
\\
& 
=\sum_{\alpha \in \text { occ. }} E_{\alpha i} E_{\alpha j}^{*} .
\end{aligned}
\end{equation}

In addition to the entanglement entropy, the correlation matrix also directly determines the density--density correlations. For $i\neq j$, using $n_i=\phi_i^\dagger \phi_i$ and Wick's theorem for Gaussian fermionic states~\cite{peschel2009-JOPA-entropy,chang-prr2020-entropy}, one obtains
\begin{equation}\label{seqdenscorr}
\begin{aligned}
\langle n_i n_j\rangle
&=\langle \phi_i^\dagger \phi_i \phi_j^\dagger \phi_j\rangle \\
&=\langle \phi_i^\dagger \phi_i\rangle \langle \phi_j^\dagger \phi_j\rangle
-\langle \phi_i^\dagger \phi_j\rangle \langle \phi_j^\dagger \phi_i \rangle \\
&=\langle n_i\rangle \langle n_j\rangle-|\Omega_{ij}|^2.
\end{aligned}
\end{equation}
Therefore, the density correlation is
\begin{equation}\label{seqconncorr}
\langle n_i n_j\rangle-\langle n_i\rangle\langle n_j\rangle
=-|\Omega_{ij}|^2.
\end{equation}

\subsection{\texorpdfstring{{Volume-law coefficient and relation to rainbow states}}{Volume-law coefficient and relation to rainbow states}}
\label{sec:rainbow}
{
In Fig.~3(b) of the main text, the entanglement entropy of the half-filled state of $\hat H_{\mathcal{AC}}$ follows the volume law $S_\ell\simeq\ell\ln 2$. Here we derive the coefficient $\ln 2$ and clarify the structure of the state.

We take the ideal cutoff model [Eq.~(\ref{eq:ideal_cutoff})] with $N/2<R<N$ and write $M=N-R-1$. The side-band subspace consists of $\mathcal A=\{1,\dots,M\}$ and $\mathcal C=\{R+2,\dots,N\}$, and we label its sites as $a_i=i$ and $c_j=R+1+j$ with $i,j=1,\dots,M$. All pairs of sites inside $\mathcal A$ or inside $\mathcal C$ are connected by the hopping $t$, whereas $a_i$ and $c_j$ are connected only if their distance $R+1+j-i$ does not exceed $R$, i.e., if $j<i$. The projected single-particle Hamiltonian is therefore
\begin{equation}
    h_{\mathcal{AC}}=t\,(I-J)+t\,D,\qquad
    D=\begin{pmatrix}0&T\\ T^{\mathsf T}&0\end{pmatrix},\qquad
    T_{ij}=\begin{cases}1,& j\ge i,\\ 0,& j<i,\end{cases}
    \label{eq:hAC_decomp}
\end{equation}
where $J$ is the $2M\times2M$ matrix with all entries equal to one. The first term is a uniform all-to-all hopping, and $D$ removes the bonds longer than $R$. These missing bonds connect only $\mathcal A$ with $\mathcal C$.

We first consider $D$ alone. With the singular-value decomposition $T=\sum_k\sigma_k u_k v_k^{\mathsf T}$, the eigenvectors of $D$ are $(u_k,\pm v_k)/\sqrt2$ with eigenvalues $\pm\sigma_k$. Since $T$ is invertible, all $\sigma_k>0$, and the half-filled state occupies the $M$ modes $(u_k,-v_k)/\sqrt2$. Its correlation matrix is
\begin{equation}
    \Omega=\frac12\begin{pmatrix}I&-O\\ -O^{\mathsf T}&I\end{pmatrix},\qquad
    O=\sum_k u_k v_k^{\mathsf T},
\end{equation}
where $O$ is orthogonal. The block $\Omega_{\mathcal{AA}}=I/2$ shows that every site of $\mathcal A$ is maximally entangled with $\mathcal C$, so that $S_\ell=\ell\ln 2$ exactly for $\ell\le M$. Up to a sign, the state reads
\begin{equation}
    \ket{\Psi}=\prod_{i=1}^{M}\frac{\hat c_{a_i}^{\dagger}-\hat\beta_i^{\dagger}}{\sqrt2}\ket{0},\qquad
    \hat\beta_i^{\dagger}=\sum_{j=1}^{M}O_{ij}\,\hat c_{c_j}^{\dagger}.
    \label{eq:rainbow_form}
\end{equation}
This is the rainbow state~\cite{vitagliano2010,ramirez2015,langlett2022} up to a single-particle rotation within $\mathcal C$. Since $J$ has rank one, adding $t(I-J)$ changes the entropy only by a sub-extensive amount. Numerically, $M\ln 2-S_M=1.41$ and $1.56$ for $M=200$ and $800$, and linear fits of $S_\ell$ give slopes $0.997\ln 2$ and $0.999\ln 2$. The coefficient therefore remains $\ln 2$. The two states are compared in Fig.~\ref{figrainbow}. In the rainbow state, the partner of site $i$ is its mirror site, which gives concentric pairs [Fig.~\ref{figrainbow}(a)]. Here the partner mode $\hat\beta_i$ sits at a distance $R$ from site $i$ [Fig.~\ref{figrainbow}(b)]: for the ideal cutoff it is shared mainly between the two sites at distances $R$ and $R+1$, with $|\Omega_{i,i+R}|\simeq|\Omega_{i,i+R+1}|\simeq1/\pi$, and for the hopping profile of the main text it is nearly a single site, with $|\Omega_{i,i+R}|\simeq0.49$ (a perfect pair has $1/2$). For a block that starts at the boundary, as in the main text, the two states have the same entropy, because the block cuts one pair per site in both cases. They differ for other cuts: a block centered in the middle of the chain has zero entropy in the rainbow state, but a volume-law entropy here.

\begin{figure}[tb]
    \centering
    \includegraphics[width=0.62\linewidth]{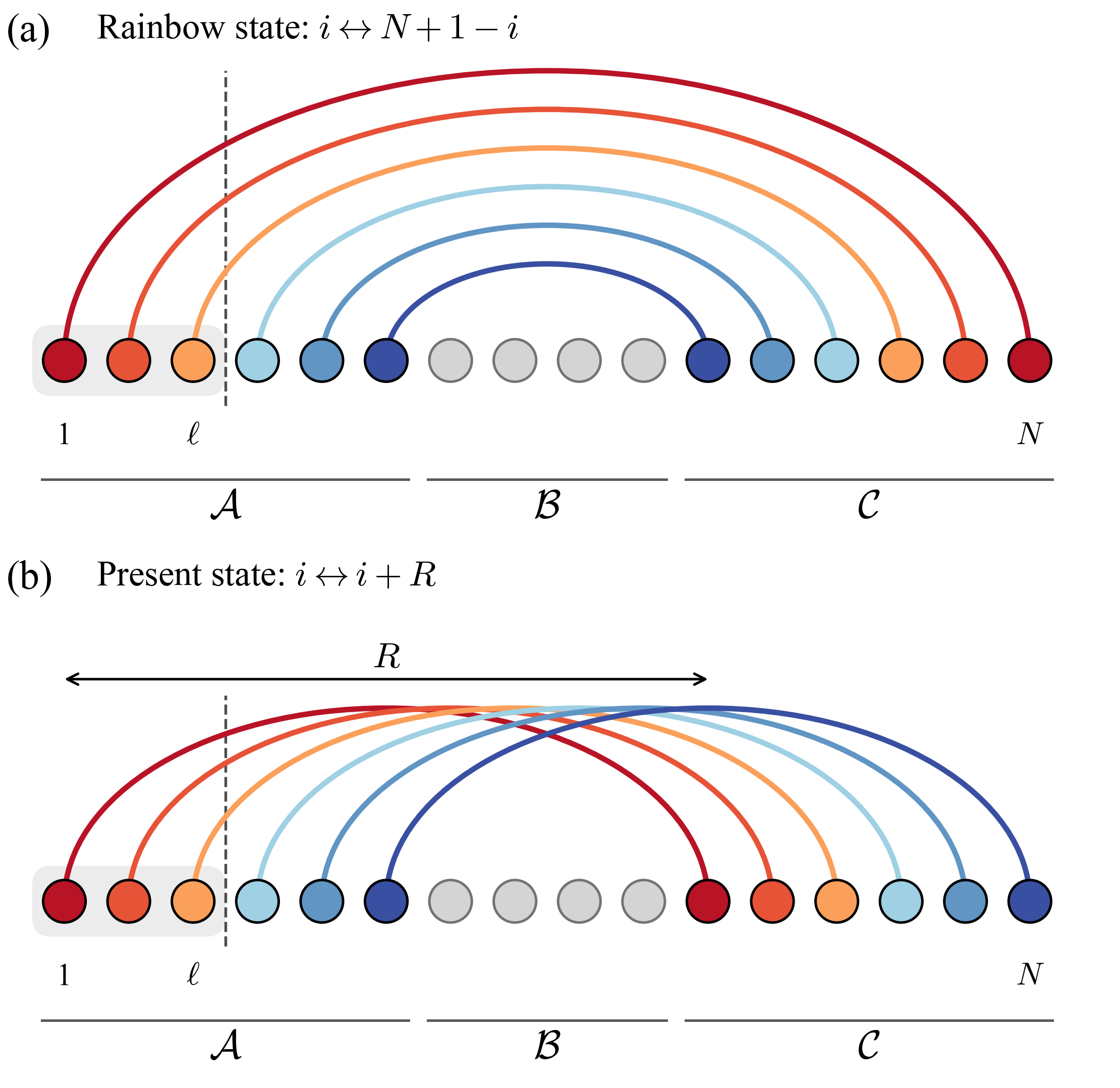}
    \caption{ Schematic comparison of the rainbow state and the half-filled state of $\hat H_{\mathcal{AC}}$.
(a)~Rainbow state between $\mathcal A$ and $\mathcal C$: site $i$ is paired with its mirror site $N+1-i$, which gives concentric pairs.
(b)~Present state: site $i$ of $\mathcal A$ is paired with a partner at the fixed distance $R$ in $\mathcal C$.
Sites of the same color form a pair, and the sites of $\mathcal B$ (gray) take no part in the pairs. In both states, a block $[1,\ell]$ inside $\mathcal A$ (shaded) cuts $\ell$ pairs (dashed line), and each pair contributes $\ln 2$ to $S_\ell$.}
    \label{figrainbow}
\end{figure}

}

\subsection{\texorpdfstring{{ Correlations and entanglement for $R<N/2$}}{Correlations and entanglement for R<N/2}}
\label{sec:clusters}
{
\begin{figure}[tb]
    \centering
    \includegraphics[width=0.9\linewidth]{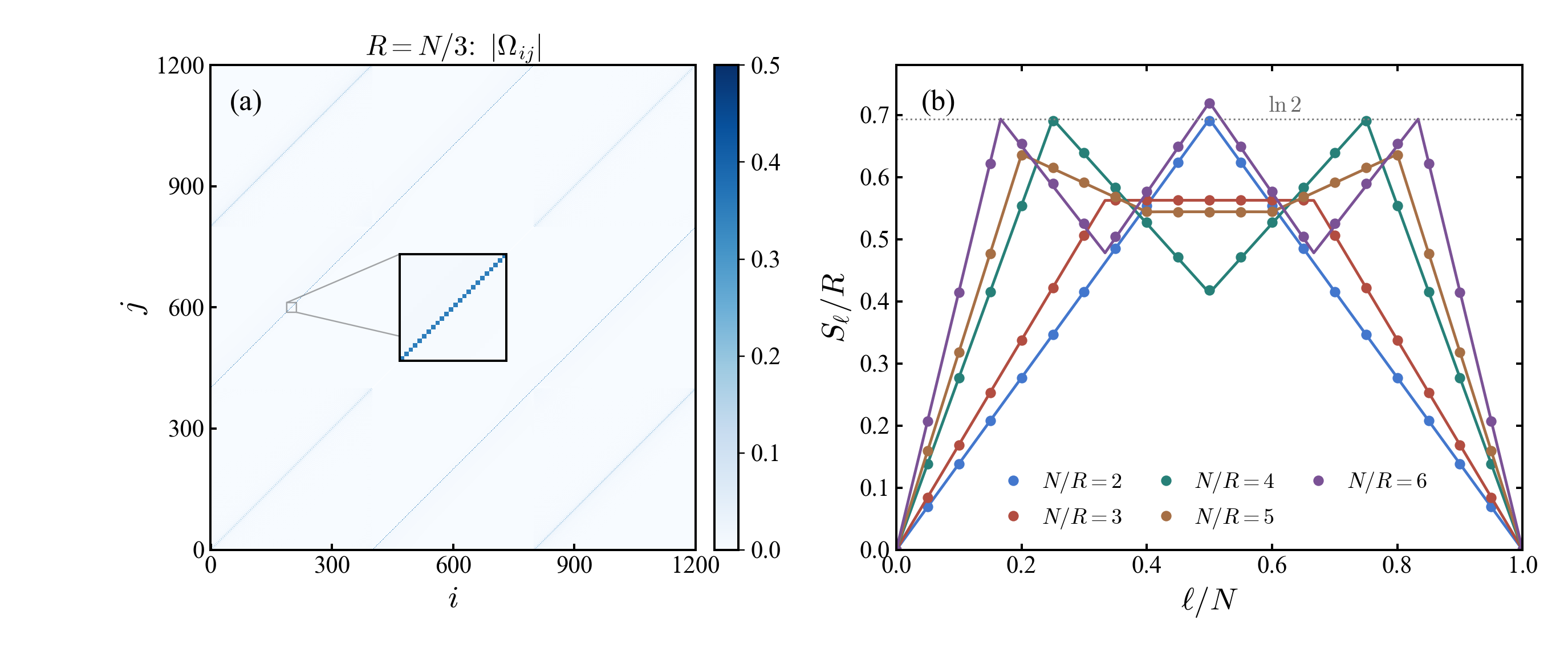}
    \caption{Correlations and entanglement for $R<N/2$.
(a)~Correlation matrix $|\Omega_{ij}|$ of the half-filled state for $R=N/3$ (diagonal masked). The inset magnifies the line $j=i+R$.
(b)~Entanglement entropy $S_\ell$ of the block $[1,\ell]$, in units of $R$, for $N/R=2,\dots,6$. Dots: full Hamiltonian. Solid lines: cluster model without free parameters (see text). Dotted line: $\ln 2$.
In all plots, $N=1200$, $\xi_1/N=25$, $\xi_2/N=0.025$, and the lowest $N/2$ orbitals are filled.}
    \label{figs4}
\end{figure}

The main text focuses on $N/2<R<N$, where each site of $\mathcal A$ is paired with one site at distance $R$. For $R<N/2$, the pairs are replaced by clusters of several sites at positions $x+mR$, with $x=1,\dots,R$ and integer $m\ge0$. We illustrate this for integer $N/R$, where every cluster has $N/R$ sites.

For $R=N/3$, the dominant correlations lie on the lines $|i-j|=R$ [Fig.~\ref{figs4}(a)]: the middle site of each cluster $\{x,x+R,x+2R\}$ is correlated with both end sites, with $\Omega_{i,i+R}\simeq0.35$, whereas the two end sites are uncorrelated, $\Omega_{i,i+2R}\simeq0.01$. For $R=N/4$, we find $\Omega_{i,i+mR}\simeq0.443,\ 0.000,\ -0.212$ for $m=1,2,3$. These values are close to those of a half-filled open chain formed by the sites of one cluster, $\sqrt2/4\simeq0.354$ and $0$ for three sites, and $1/\sqrt5\simeq0.447$, $0$, and $-0.224$ for four sites.

The entanglement entropy reflects this structure [Fig.~\ref{figs4}(b)]. $S_\ell$ is piecewise linear, and its slope changes whenever the cut crosses a multiple of $R$. For $N/R=3$, $S_\ell/R$ grows to $0.562$ at $\ell=R$ and then stays constant up to $\ell=2R$. For $N/R=4$, it takes the values $0.690$, $0.418$, and $0.690$ at $\ell=R,2R,3R$: the entropy decreases when the block starts to include sites that belong to the same clusters as sites already inside. The solid lines show a cluster model in which the sites of each cluster form a half-filled open chain; for odd $N/R$, each cluster has one zero mode, and these zero modes form a half-filled Fermi sea along $x$. This model has no free parameters and reproduces $S_\ell$ of the full Hamiltonian.
}

\section{Towards the realizations}
\subsection{Mapping to different models}

The nonlocal hopping Hamiltonian studied in the main text is quadratic, but the same effective single-particle physics can arise in a variety of physical settings. The most direct realization is a fermionic hopping model with conserved particle number,
\begin{equation}
    \hat{H}
    =
    -
    \sum_{\langle m,n\rangle}
    t_{mn}
    \hat{c}_m^\dagger \hat{c}_n
    +\mathrm{H.c.},
\end{equation}
which is precisely the form analyzed in the main text.
The same single-particle matrix can also be engineered in coupled oscillator arrays,
\begin{equation}
    H
    =
    \sum_n
    \left[
    -\frac{\partial^2}{\partial x_n^2}
    +
    \omega_0^2 x_n^2
    \right]
    +
    \frac{1}{2}
    \sum_{\langle m,n\rangle}
    k_{mn}
    \left(x_m-x_n\right)^2 .
\end{equation}
This provides the basis for the mechanical-metamaterial implementation discussed in Sec.~\ref{III}.

Besides, this nonlocal model can emerge as the low-energy description of an interacting spin system. Consider a long-range spin-$1/2$ chain in a longitudinal field,
\begin{equation}
\hat{H}_{\mathrm{spin}}
=
-\sum_{j<\ell}
\left(
J^x_{j\ell}\hat{\sigma}_j^x\hat{\sigma}_\ell^x
+
J^y_{j\ell}\hat{\sigma}_j^y\hat{\sigma}_\ell^y
\right)
+
h\sum_j \hat{\sigma}_j^z ,
\end{equation}
with $h>0$. Introducing
\begin{equation}
J^\pm_{j\ell}=\frac{J^x_{j\ell}\pm J^y_{j\ell}}{2},
\end{equation}
one may rewrite the Hamiltonian as
\begin{equation}
\hat{H}_{\mathrm{spin}}
=
-2\sum_{j<\ell}J^+_{j\ell}
\left(
\hat{\sigma}_j^+\hat{\sigma}_\ell^-+
\hat{\sigma}_j^-\hat{\sigma}_\ell^+
\right)
-2\sum_{j<\ell}J^-_{j\ell}
\left(
\hat{\sigma}_j^+\hat{\sigma}_\ell^+
+
\hat{\sigma}_j^-\hat{\sigma}_\ell^-
\right)
+
h\sum_j \hat{\sigma}_j^z .
\end{equation}
Using the Jordan--Wigner transformation,
\begin{equation}
\hat{\sigma}_j^+
=
\hat{c}_j^\dagger
\prod_{m<j}(1-2\hat{n}_m),\qquad
\hat{\sigma}_j^-
=
\prod_{m<j}(1-2\hat{n}_m)\hat{c}_j,\qquad
\hat{\sigma}_j^z=2\hat{n}_j-1,
\end{equation}
with $\hat{n}_j=\hat{c}_j^\dagger\hat{c}_j$, one finds for $j<\ell$
\begin{equation}
\hat{\sigma}_j^+\hat{\sigma}_\ell^-
=
\hat{c}_j^\dagger
\left[
\prod_{m=j}^{\ell-1}(1-2\hat{n}_m)
\right]
\hat{c}_\ell ,
\end{equation}
and
\begin{equation}
\hat{\sigma}_j^+\hat{\sigma}_\ell^+
=
\hat{c}_j^\dagger
\left[
\prod_{m=j}^{\ell-1}(1-2\hat{n}_m)
\right]
\hat{c}_\ell^\dagger .
\end{equation}
Therefore, the spin Hamiltonian is mapped exactly to
\begin{equation}
\begin{aligned}
\hat{H}_{\mathrm{spin}}
=
&-2\sum_{j<\ell}J^+_{j\ell}
\left[
\hat{c}_j^\dagger
\left(
\prod_{m=j}^{\ell-1}(1-2\hat{n}_m)
\right)
\hat{c}_\ell
+\mathrm{H.c.}
\right]
\\
&-2\sum_{j<\ell}J^-_{j\ell}
\left[
\hat{c}_j^\dagger
\left(
\prod_{m=j}^{\ell-1}(1-2\hat{n}_m)
\right)
\hat{c}_\ell^\dagger
+\mathrm{H.c.}
\right]
+
2h\sum_j \hat{n}_j
-
Nh .
\end{aligned}
\end{equation}

For $h>0$, the large-field ground state is the fully polarized paramagnetic state
\begin{equation}
\ket{\downarrow_1\downarrow_2\cdots\downarrow_N},
\end{equation}
which corresponds to the fermion vacuum. In this regime, the terms proportional to $J^-_{j\ell}$ change the fermion number by two and are energetically suppressed by the large longitudinal field. To leading order in the large-$h$ limit, these number-nonconserving terms can therefore be neglected.

We further focus on the low-energy sector containing only a small number of spin flips above the polarized background. In this sector,
\begin{equation}
\prod_{m=j}^{\ell-1}(1-2\hat{n}_m)\simeq 1,
\end{equation}
so the Jordan--Wigner string becomes trivial. The effective Hamiltonian reduces to
\begin{equation}
\hat{H}_{\mathrm{eff}}
\simeq
-2\sum_{j<\ell}J^+_{j\ell}
\left(
\hat{c}_j^\dagger\hat{c}_\ell+
\hat{c}_\ell^\dagger\hat{c}_j
\right)
+
2h\sum_j\hat{n}_j
-
Nh .
\end{equation}
Up to an additive constant and a chemical-potential shift, this is the noninteracting hopping Hamiltonian studied in the main text. If $J^+_{j\ell}$ is engineered to satisfy the same finite-range condition as the hopping amplitudes there, the paramagnetic low-energy sector of this spin model inherits the same multipartite modes, spectral plateaus, and reconstruction phenomena.

 \begin{figure}[t]
 	\centering
 	\includegraphics[width=18cm]{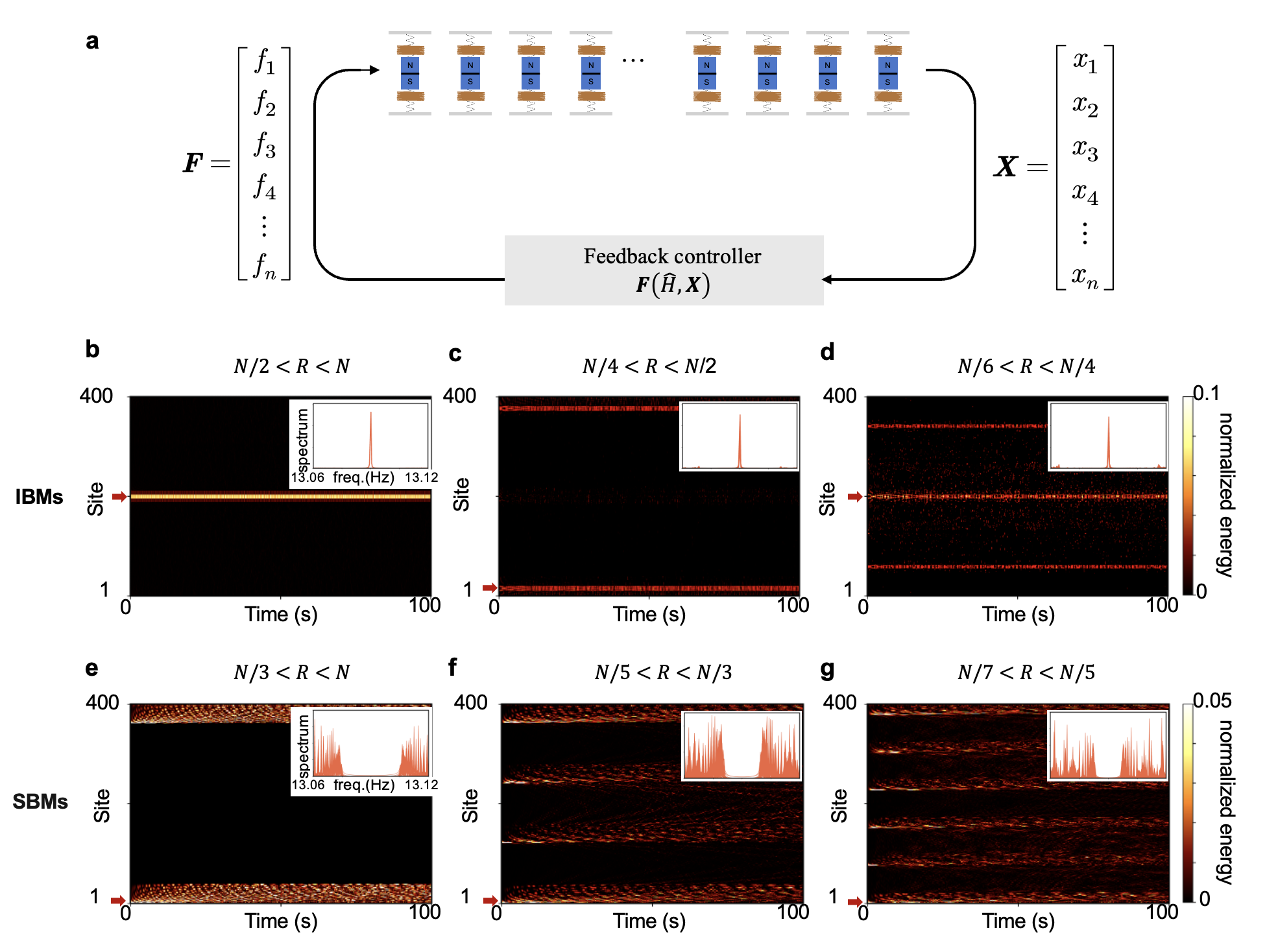}
 	\caption{Simulating real-space fragmentation by its nonequilibrium dynamics in a mechanical-metamaterial platform. (a)~Schematic implementation of nonlocal coupling in a mechanical system. 
The Hamiltonian can be realized through applied forces that are responsive to real-time measurements. 
The mechanical arrays consist of $N$-unit modular mechanical oscillators.
Each unit contains embedded accelerometers for the real-time measurement of proxies for the position ($x$) and momentum ($p$), a set of two springs, and a dipole magnet embedded in a pair of anti-Helmholtz coils for the application of forces. 
Real-time feedback forces $F$, which depends on the real-time measurements $x_i$ and $p_i$, is used to implement the target Hamiltonian $H$.  
(b-g)~Direct observation of real-space fragmentation by the dynamic behaviors in mechanical oscillators. 
Top row:~The time evolution of the oscillators' energies in different coupling ranges (b) $R=210$, (c) $R=180$, and (d) $R=70$, where the red arrows denote the initially shaking oscillators, exciting the IBMs.
Bottom row:~The time evolution of the oscillators' energies with (e) $R=360$, (f) $R=120$, and (g) $R=75$, exciting the SBMs.
The insets show the frequency spectrum, obtained through a Fourier transform of the dynamical evolution of the oscillators' positions or momenta for 500 s. All insets are plotted within the same frequency range, with the vertical axis representing the spectrum in arbitrary units. The spectrum aligns well with its eigenvalues: IBMs are degenerate and local at the center of the band, while SBMs locate at the two sides.
Here, the simulated parameters (hopping strength and natural frequency) are given by from Ref.~\cite{tian2023observation}, with $ t_l/2\pi = 30$ mHz (hopping strength) and the natural frequency of each oscillator is set at $ f_0 = 13.06 $ Hz. In this platform, the effective hopping amplitudes are programmably generated through real-time feedback control, allowing us to implement the idealized nonlocal hopping profile considered here, with uniform couplings $t_\ell=1$ for $\ell<R$ and vanishing couplings $t_\ell=0$ for $\ell>R$.
 	 }
     \label{figs2}
\end{figure}

Thus, the strongly nonlocal physics discussed in this work is not restricted to a strictly noninteracting fermionic lattice. It can be realized directly in particle-conserving hopping models, simulated through coupled oscillator platforms, and emerge effectively from the low-energy excitations of
interacting long-range spin systems.

\subsection{Experimental simulations}
\label{III}
Recent advances in engineered systems---including metamaterials~\cite{sirota-Prl2020-mechanics,tian2023observation,anandwade2023-syn}, circuit arrays~\cite{albert-prl2015-circuits,blais2021-rmp}, and cold atoms in cavity~\cite{Monroe2021} and synthetic dimension~\cite{meier2018a,chen2025a,chen2024-syn,kanungo2022a}---provide promising platforms for exploring nonlocal models. As a concrete example,
We now discuss how the real-space fragmented modes can be probed in a programmable mechanical platform. 
The purpose here is not to give a full account of the experimental apparatus, which has been described in our previous paper~\cite{tian2023observation}, but to show that the nonlocal hopping Hamiltonian can be implemented through feedback-controlled oscillator dynamics.

The basic idea is to encode the single-particle wave function in the complex amplitudes of a set of mechanical oscillators. 
For oscillator \(j\), we define a complex amplitude
\begin{equation}
    \alpha_j=\sqrt{\frac{\omega}{2}}X_j+i\sqrt{\frac{1}{2\omega}}P_j ,
\end{equation}
where \(X_j\) and \(P_j\) are rescaled position and momentum variables. 
Linear feedback forces generate couplings between different oscillators. 
After applying the rotating-wave approximation, valid when the feedback-induced couplings are weak compared with the natural oscillation frequency, the oscillator dynamics is described by the effective Hamiltonian
\begin{equation}
   \hat{H}_{\rm eff}
   =
   \sum_j \omega \hat{\alpha}_j^\dagger \hat{\alpha}_j
   -
   \sum_{i,j} J_{ij}\hat{\alpha}_i^\dagger \hat{\alpha}_j ,
\end{equation}
where the programmable matrix \(J_{ij}\) is set by the feedback force. 
Choosing \(J_{ij}=t_{|i-j|}\) therefore realizes the nonlocal hopping model, up to an overall frequency offset.

In the mechanical implementation, the position and momentum quadratures of each oscillator are measured in real time. 
The feedback forces are then applied according to the target coupling matrix \(J_{ij}\). 
This allows one to program long-range hopping profiles, including the idealized form used in the main text, with nearly uniform hopping for \(\ell<R\) and strongly suppressed hopping for \(\ell>R\). 
The experimental details of the sensing and feedback protocol can be found in Refs.~\cite{tian2023observation,anandwade2023-syn}.

The primary observables are the time-dependent quadratures \(x_j(t)\) and \(p_j(t)\). 
From them, we reconstruct the site-resolved intensity
\begin{equation}
     I_j(t)=|\alpha_j(t)|^2 ,
\end{equation}
which is the classical analogue of the probability profile \(|\psi_j(t)|^2\) in the quantum hopping model. 
The simulated dynamics in Fig.~\ref{figs2} show the real-space localization of both intermediate-band modes (IBMs) and side-band modes (SBMs). 
The number of spatial partitions and their positions agree with the theoretical predictions.
By Fourier transforming the measured position and momentum 
signals, we extract the frequency spectra shown in the insets of 
Fig.~\ref{figs2}. The IBM spectra are concentrated near the center of the band, 
whereas the SBM spectra appear near the band edges, consistent with the 
theoretical energy spectra.

\begin{figure}[tb]
	\centering
	\includegraphics[width=18cm]{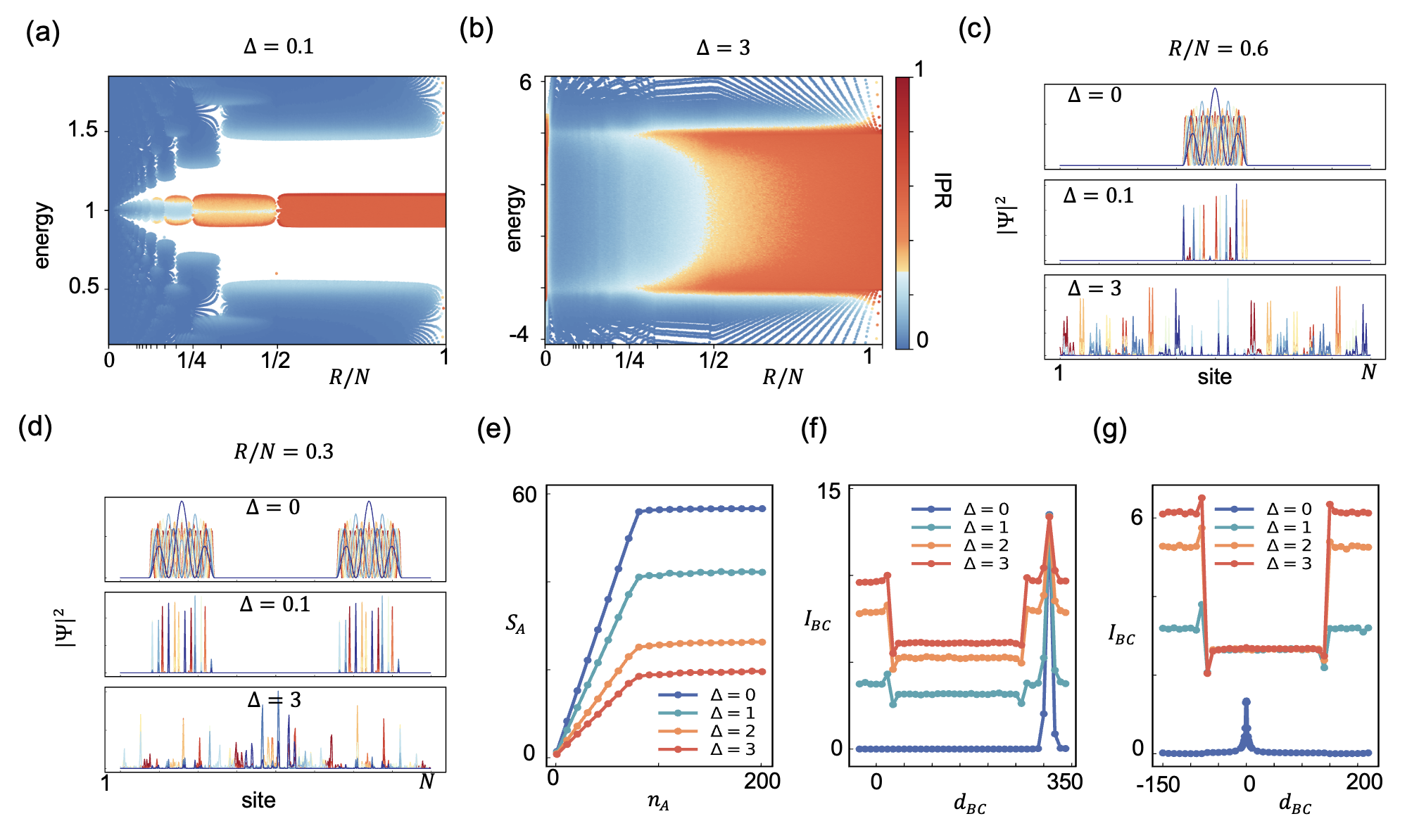}
	\caption{{Effect of on-site disorder.} 
		(a,b),~Energy spectrum in the presence of on-site disorder with intensity (a) $\Delta=0.1$ and (b) $\Delta=3$.
		(c,d)~Wavefunction of IBMs with (c) $R/N=0.6$ and (d) $R/N=0.3$, where different colors mark different modes.
		(e)~Entanglement entropy of half-filling ground state as a function of the size of subsystem with $R=320$ in different on-site disorder strengths.
		(f,g)~Mutual information under different disorder strengths, with (f) $x_B=50$ and (g) $x_B=170$. In all plots, the disorder potential is set with $
  \sum_{j=1}^N \Delta \cos(2\pi\beta j + \phi_j) c_j^{\dagger}c_j,
$
where $\Delta$ denotes the disorder strength, $\beta = (\sqrt{5}-1)/2$ is an irrational number, and $\phi_j$ represents a random phase. The results are averaged over 200 repetitions of randomly chosen $\{\phi_j\}$. 
In all plots, we take $N=400$, with uniform couplings $t_\ell=1$ for $\ell<R$ and vanishing couplings $t_\ell=0$ for $\ell>R$.}
	\label{figs3} 
\end{figure}

\section{Effects of disorder}
In systems with short-range coupling, a strong enough on-site disorder usually leads to Anderson localization. In this section, we investigate the disorder effects under nonlocal coupling model. 

Figs.~\ref{figs3}(a-b) exhibit the single-particle energy spectra under the different on-site disorder strengths. 
Under weak disorder, energy gaps and plateau-like features are still preserved, as shown in Fig.~\ref{figs3}(a). To illustrate the multipartition properties, we examine the distribution of IBMs under different disorder strengths in Figs.~\ref{figs3}(c) and \ref{figs3}(d), respectively. In the absence of disorder, IBM wavefunctions are distributed in either single- or bi-partite domains, depending on the ratio $ R/N $. With weak disorder, although individual mode wavefunctions become more localized (different colors indicate different eigenmodes in Figs.~\ref{figs3}(c) and \ref{figs3}(d)), the overall dome configuration remains prominent. As a result, the system forms a novel multipartite localization state, where the single-particle wavefunction is localized in multiple small regions that are spatially separated, which is different from the traditional short-range Anderson localization that is only localized in a single small area.

When disorder strength becomes sufficiently large, energy gaps vanish, and the branched band structure is entirely disrupted (Fig.~\ref{figs3}(b)). The multipartite wavefunction distributions are also destroyed, as shown in the lower panels of Figs.~\ref{figs3}(c) and \ref{figs3}(d). 
An interesting finding is that while a conventional Anderson localization state is found in the short-range coupling limit with $R/N \to 0$ (the left orange region in Fig.~\ref{figs3}(b)), the increase of hopping range first impedes localization and leads to a blue region with small IPR until $R/N \sim 1/2$, and then enhances localization to another localized state.

Despite the presence of strong on-site disorder, the entanglement entropy of the many-body ground state exhibits notable robustness. As shown in Fig.~\ref{figs3}(e), disorder substantially changes the magnitude of $S_A$, while the position at which its scaling behavior changes remains nearly unchanged. To understand this robustness, it is necessary to figure out how the entanglement entropy change when the subsystem $A$ is enlarged by a small amount under disorder.

 Let $A$ be a contiguous subsystem extending from the left boundary to site $x_B-1$. We then append a small block $B$ of $\ell_B=10$ consecutive sites immediately to the right of $A$, with
$A'=A\cup B.
$.
The remaining part of the chain is denoted by $E$, such that the full system is partitioned as
\begin{equation}
A\cup B\cup E.
\end{equation}
Here, $B$ is precisely the small block added when $A$ is enlarged to $A'$. The corresponding increment of entanglement entropy is
\begin{equation}
\delta S_A
\equiv
S(A')-S(A)
=
S(A\cup B)-S(A).
\label{eq:entropy_increment}
\end{equation}

The physical meaning of $\delta S_A$ can be seen by comparing the entanglement cuts before and after adding $B$,
\begin{equation}
A\,|\,BE
\qquad\longrightarrow\qquad
AB\,|\,E,
\label{eq:moving_cut}
\end{equation}
which can be characterized by mutual information.
Specifically, the mutual information between two subsystems $X$ and $Y$ is defined as
\begin{equation}
    I(X:Y)
\equiv
S(\rho_X)+S(\rho_Y)-S(\rho_{XY}),
\end{equation}
which quantifies the total correlations between them. Therefore, the entropy increment satisfies the exact relation
\begin{equation}
\delta S_A
=
\frac{1}{2}
\left[
I(B:E)-I(B:A)
\right].
\label{eq:entropy_mutual_information}
\end{equation}

Equation~\eqref{eq:entropy_mutual_information} gives a direct correlation interpretation of the entanglement-entropy growth. If the newly added block $B$ is more strongly correlated with the remaining exterior $E$ than with the original subsystem $A$, then $\delta S_A>0$ and the entropy continues to grow. Conversely, if the correlations of $B$ with the two sides are nearly balanced, then $\delta S_A$ becomes small. 

To evaluate the detailed contributions of $I(B:E)$ and $I(B:A)$, we therefore introduce a second small subsystem $C$ as a movable block to verify the correlations between $ B$ and the rest sites. 
The position of $B$ is kept fixed, while $C$ is translated along the chain. We denote the leftmost sites of $B$ and $C$ by $x_B$ and $x_C$, respectively, and use the signed separation
\begin{equation}
d_{BC}
=
x_C-x_B-\ell_B,
\end{equation}
with $\ell_B=10$. With this, negative and positive values of $d_{BC}$ place the probe $C$ on opposite sides of $B$. We then calculate
\begin{equation}
I_{BC}
\equiv
I(B:C)
=
S(\rho_B)+S(\rho_C)-S(\rho_{BC}).
\label{eq:IBC}
\end{equation}

The results are shown in Figs.~\ref{figs3}(f) and \ref{figs3}(g) by varying the separation $d_{BC}$. When $R\geq N/2$, if subsystem $B$ is placed within the range $[1,N-R]$, the mutual information $I_{BC}$ indicates a stronger nonlocal correlation with a distant region to the right. Such an asymmetric correlation profile favors a finite increase in the entanglement entropy as the subsystem size grows. In contrast, when $B$ is positioned within the range $[N-R+1,N/2]$, as shown in Fig.~\ref{figs3}(g), $I_{BC}$ is approximately symmetric on the two sides. The correlations across the two sides are therefore more balanced, leading to only a small change in the entanglement entropy upon further increasing the subsystem size and hence to the plateau-like behavior observed in Fig.~\ref{figs3}(e).


%